\documentclass[a4paper,fleqn]{cas-sc}

\usepackage[authoryear,longnamesfirst]{natbib}
\usepackage{lineno}
\usepackage{algorithm}
\usepackage{algpseudocode}
\usepackage{subcaption}
\usepackage{amsmath}
\usepackage{booktabs}
\usepackage{multirow}
\usepackage{xcolor}

\def\tsc#1{\csdef{#1}{\textsc{\lowercase{#1}}\xspace}}
\tsc{WGM}
\tsc{QE}
\newcommand{\dn}{$\downarrow$}
\newcommand{\up}{$\uparrow$}
\newcommand{\best}[1]{\textbf{#1}}

\begin{document}
\let\WriteBookmarks\relax
\def\floatpagepagefraction{1}
\def\textpagefraction{.001}
\renewcommand{\topfraction}{0.9}
\renewcommand{\bottomfraction}{0.8}
\renewcommand{\textfraction}{0.1}
\renewcommand{\floatpagefraction}{0.8}
\setcounter{topnumber}{3}
\setcounter{bottomnumber}{2}
\setcounter{totalnumber}{5}

% Short title
\shorttitle{Latent-Space Data Assimilation and Bias Correction via a Conditional Denoising Diffusion Probabilistic Model}

% Short author
\shortauthors{E. Mele et al.}

% Main title of the paper
\title [mode = title]{Latent-Space Data Assimilation and Bias Correction via a Conditional Denoising Diffusion Probabilistic Model}

\author[1,2]{Emanuele Mele}[orcid=0000-0001-9297-1434]
\ead{emanuele.mele@unisalento.it}
\credit{Investigation; Conceptualization; Methodology; Data Curation; Formal Analysis; Software; Validation; Writing original draft}

\author[1,2]{Italo Epicoco}[orcid=0000-0002-6408-1335]
\cormark[1]
\ead{italo.epicoco@unisalento.it}
\credit{Conceptualization; Formal analysis; Investigation; Methodology; Supervision; Validation; Writing – original draft}

\author[1]{Massimo Cafaro}[orcid=0000-0003-1118-7109]
\ead{massimo.cafaro@unisalento.it}
\credit{Formal analysis; Investigation; Methodology; Supervision; Writing – review \& editing}

\author[1]{Angelo Coluccia}[orcid=0000-0001-7118-9734]
\ead{angelo.coluccia@unisalento.it}
\credit{Formal analysis; Investigation; Methodology; Supervision; Writing – review \& editing}

\author[2]{Emanuela Clementi}[orcid=0000-0002-5752-1849]
\ead{emanuela.clementi@cmcc.it}
\credit{Data curation; Validation; Writing – review \& editing}

\author[2]{Alessandro Grandi}[orcid=0000-0002-7372-3184]
\ead{alessandro.grandi@cmcc.it}
\credit{Data curation; Writing – review \& editing}

\author[2]{Ali Aydogdu}[orcid=0000-0002-1557-7502]
\ead{ali.aydogdu@cmcc.it}
\credit{Data curation; Validation; Writing – review \& editing}

\author[2]{Andrea Cipollone}[orcid=0000-0001-9590-0922]
\ead{andrea.cipollone@cmcc.it}
\credit{Data curation; Validation; Writing – review \& editing}

\author[2]{Carla Cardinali}[orcid=0009-0002-1070-6456]
\ead{carla.cardinali@cmcc.it}
\credit{Data curation; Validation; Writing – review \& editing}

\author[2]{Giovanni Conti}[orcid=0000-0001-5083-2671]
\ead{giovanni.conti@cmcc.it}
\credit{Data curation; Validation; Writing – review \& editing}

\author[3,2]{Paolo Oddo}[orcid=0000-0003-4451-3898]
\ead{paolo.oddo@unibo.it}
\credit{Validation; Writing – review \& editing}

\author[2]{Paola Nassisi}[orcid=0000-0003-2857-4391]
\ead{paola.nassisi@cmcc.it}
\credit{Funding acquisition; Supervision; Writing – review \& editing}

\author[2]{Simona Masina}[orcid=0000-0001-6273-7065]
\ead{simona.masina@cmcc.it}
\credit{Conceptualization; Validation; Writing – review \& editing}

\affiliation[1]{organization={University of Salento},
            addressline={Via per Monteroni},
            city={Lecce},
            postcode={73100},
            state={},
            country={Italy}}

\affiliation[2]{organization={CMCC Foundation - Euro-Mediterranean Center on Climate Change},
            addressline={Via Marco Biagi, 5},
            city={Lecce},
            postcode={73100},
            state={},
            country={Italy}
}

\affiliation[3]{organization={University of Bologna},
            addressline={Viale~Berti~Pichat~6/2},
            city={Bologna},
            postcode={40126},
            state={},
            country={Italy}
}

\cortext[1]{Corresponding author}

\begin{abstract}
Data Assimilation (DA) integrates observations with the state simulated by a numerical model to obtain a more accurate estimate of the system state. Variational and ensemble Kalman methods are the standard in operational oceanography and meteorology, but are computationally expensive and require adjoint models or large ensembles.
We propose a Conditional Denoising Diffusion Probabilistic Model (CDDPM), trained once on pairs of free-running ocean simulations and reanalyses and then used, without retraining, either to bias-correct the simulation (reanalysis-oriented generation) or to assimilate sparse satellite observations. Observations are injected in the latent space of the diffusion process: we show that the injection is the forward-noised version of a pointwise best linear unbiased estimate, whose weight $\lambda$ can be interpreted as a ratio of error variances, and that the reverse diffusion extends it with learned error correlations, over an amplitude set by the injection step $\bar t$. Land masking restricts noise and loss to ocean points, and an optional tail network (TN) post-processes the analysis towards gridded satellite products.
Over the Mediterranean Sea at 1/24$^\circ$, on two   years and against the free model (NEMO), the operational reanalysis, interpolation, learned and diffusion-based baselines, the proposed CDDPM reduces the sea surface temperature (SST) error of NEMO by 25\% with the best probabilistic score, and, without salinity observations, reduces the sea surface salinity error by 16\% and the error on salinity extremes by 40\%, the best among the compared methods. Against these gridded products, the TN reduces the sea level anomaly error by 34--35\%.
\end{abstract}


\maketitle

%======================================================================
\section{Introduction}
Data assimilation (DA) is a foundational methodology in dynamical systems, particularly in fields such as atmospheric and oceanographic forecasting, where it optimally combines numerical model estimates and observations for a more accurate and physically consistent state estimate \cite{dafundaments}. Classical techniques such as Three-Dimensional Variational Analysis (3DVar), Four-Dimensional Variational Analysis (4DVar), and the ensemble-based Kalman Filters have played a crucial role in operational systems \cite{Kalnay_2002,unifiednotation}, but rely on assumptions of linearity and Gaussian errors that can break down in high-dimensional, nonlinear systems such as ocean dynamics \cite{varMethodReview}. Variational approaches require the adjoint of the model, while ensemble methods need many members to estimate background-error covariances, can suffer from ensemble collapse \cite{bocquet2021collapse}, and require additional machinery for non-Gaussian distributions \cite{grudzien2021penkf,os-5-495-2009,grudzien2022nonlinear}.

In recent years, Machine Learning (ML) and Deep Learning (DL) have led to promising alternatives \cite{pathak2022}, reviewed in \cite{cheng2023review}. Denoising Diffusion Probabilistic Models (DDPMs) learn complex data distributions and generate realistic physical fields \cite{ddpm}; they frame assimilation as conditional sampling given a prior state and sparse observations \cite{diffDA,rozet2023sda}, and conditioning techniques developed for inpainting and super-resolution \cite{cddpm1,cddpm2,lugmayr2022repaint} impose the observations at inference time, without retraining when the observing network changes. Another critical aspect of DA is the assumption of unbiased errors. Systematic model errors are only partially handled by weak-constraint or inflated ensemble schemes, and bias correction remains an important tool \cite{yan2023bias,he2024icebcnet}; beyond statistical corrections such as quantile mapping \cite{ThemeBsl2012,bias_corr}, ML methods learn the correction from paired free-run simulations and reanalyses.

Learning-based DA methods \cite{cheng2023review} include (i) deterministic networks that map background and observations to an analysis or learn the variational solver (e.g.\ 4DVarNet, \cite{fablet2021learning}), which return a single state and are tied to the observing system seen in training; (ii) hybrid schemes that learn components of a classical DA system \cite{fang2022dlEnkf,brajard2020combining}; and (iii) generative diffusion approaches, such as DiffDA \cite{diffDA}, which re-imposes noised observations at every reverse step (RePaint, \cite{lugmayr2022repaint}), and score-based DA or diffusion posterior sampling \cite{rozet2023sda,chung2023dps}, which guide the sampling with likelihood gradients. The proposed CDDPM belongs to (iii) but differs in three respects: (a) it is conditioned on the free-running simulation and trained to output the reanalysis, so the prior itself corrects model bias; (b) observations are injected once, into the noised simulation at an intermediate diffusion step, as in SDEdit-type editing \cite{meng2022sdedit,interp}, so that only part of the reverse process is run and no likelihood gradient or adjoint is required; (c) the simulation is fused at every resolution level, with cross-attention in the bottleneck \cite{cddpm2}, and land is masked in the noise and in the loss.

Our contributions are:
\begin{enumerate}
    \item A CDDPM that maps biased numerical simulations to reanalysis states, unlike \cite{gencast}, which is designed for forecasting, and corrects systematic model errors while assimilating sparse satellite observations through latent-space conditioning.
    \item An adjoint-free assimilation strategy that injects observations into the noisy latent state, starting the reverse diffusion from the numerical background instead of pure noise \cite{diffDA}. We show that the injection is the forward-noised version of a pointwise best linear unbiased estimate (BLUE), which allows the blending weight $\lambda$ to be interpreted as an error-variance ratio and the injection step $\bar t$ as the amplitude of the learned correction, and that the reverse diffusion can be regarded as an extension of this estimate, since it learns from data the spatial and cross-variable error correlations that a BLUE requires to be prescribed.
    \item Land masking and an optional convolutional tail network that adapts the outputs to gridded satellite fields, whose benefits and costs in terms of physical consistency we quantify.
\end{enumerate}
The method is evaluated on two   years against interpolation techniques, learned and diffusion-based baselines, with probabilistic, physical and ablation diagnostics.

%======================================================================
\section{Background}
\label{sec1}

\subsection{Problem formulation}
\label{probform}
Given an estimated state vector \(\mathbf{s}_i \in \mathbb{R}^{n}\), representing the numerical model estimate of a given physical field at time step \(i\), where \(n\) denotes the number of points on a fixed spatial grid, and a set of sparse observations \(\mathbf{y}_i \in \mathbb{R}^{m}\), with \(m \ll n\), the goal of sequential DA is to optimally combine these two sources of information into an improved estimate \(
\mathbf{\hat{s}}_i = f(\mathbf{s}_i, \mathbf{y}_ i),
\;
f: \mathbb{R}^n \times \mathbb{R}^m \to \mathbb{R}^n
\), which approximates the true (and unknown) physical state \(\mathbf{s}_i^*\). In a probabilistic view, \(f(\boldsymbol{\cdot},\boldsymbol{\cdot})\) is replaced by sampling from the conditional distribution \(p(\mathbf{\hat{s}}_i|\mathbf{s}_i,\mathbf{y}_i)\). Since \(\mathbf{s}_i^*\) is unknown, the best available approximation of the true state is used as reference during training.

\subsection{Denoising Diffusion Probabilistic Model}
\label{ddpm}
The denoising diffusion probabilistic model \cite{ddpm} maps a sample \(\mathbf{x} \sim \mathcal{D}\) through a series of latent variables \(\mathbf{z}_1, \dots, \mathbf{z}_T\) by gradually adding white noise \(\boldsymbol{\epsilon} \sim \mathcal{N}(\mathbf{0},\mathbf{I})\) (\textit{forward} or \textit{diffusion process}):
\begin{eqnarray}
\label{forward1}
  \mathbf{z}_t &=& \sqrt{1-\beta_t} \cdot \mathbf{z}_{t-1} + \sqrt{\beta_t} \cdot \boldsymbol{\epsilon}_t \quad \forall t \in \{1, \dots, T\}, \quad \mathbf{z}_0=\mathbf{x},
\end{eqnarray}
where the hyperparameters \(\beta_t \in [0,1]\) are the \textit{noise schedule}. Expanding Eq.~\eqref{forward1} recursively gives the closed form \cite{prince}
\begin{eqnarray}
 \mathbf{z}_t &=& \sqrt{\alpha_t} \cdot \mathbf{x} + \sqrt{1-\alpha_t} \cdot \boldsymbol{\epsilon}_t, \qquad q(\mathbf{z}_t |\mathbf{x}) \sim \mathcal{N}(\sqrt{\alpha_t}\mathbf{x},(1-\alpha_t)\mathbf{I}),
 \label{eq:dmforward}
\end{eqnarray}
where \(\alpha_t = \prod_{s=1}^t (1-\beta_s)\). After enough steps \(q(\mathbf{z}_T) \sim \mathcal{N}(\mathbf{0},\mathbf{I})\), which is easy to sample. The forward process has no learnable parameters.

To reverse the process, the decoder starts from \(\mathbf{z}_T \sim \mathcal{N}(\mathbf{0}, \mathbf{I})\) and learns the inverse mappings
\begin{eqnarray}
 q(\mathbf{z}_{t-1} |\mathbf{z}_{t},\boldsymbol{\phi}_t) &\sim& \mathcal{N}(\mathbf{g}_t[\mathbf{z}_t,\boldsymbol{\phi}_t],\sigma_t^2\mathbf{I})  \quad \forall t \in \{T ,\dots, 1\},
\end{eqnarray}
where \(\mathbf{g}_t[\mathbf{z}_t,\boldsymbol{\phi}_t]\) is a neural network with parameters \(\boldsymbol{\phi}_t\), \(\mathbf{z}_0=\mathbf{x}\), and \(\sigma_t^2\) is predetermined, usually \(\sigma_t^2=\beta_t\). This works when the \(\beta_t\) are small and \(T\) is large. By applying a reparameterization trick to the Evidence Lower Bound (ELBO), the network is trained to predict the added noise by minimizing \cite{prince}:
\begin{eqnarray}
    \mathcal{L}(\boldsymbol{\phi}) =
    \mathbb{E}_{\substack{
        \mathbf{x} \sim \mathcal{D}, \\
        \boldsymbol{\epsilon} \sim \mathcal{N}(\mathbf{0}, \mathbf{I}), \\
        t \sim \mathcal{U}(\{1, \dots, T\})
    }} \left[
    \left\|
    \boldsymbol{\epsilon} -
    \mathbf{g}_t\left[
    \sqrt{\alpha_t} \, \mathbf{x} +
    \sqrt{1 - \alpha_t} \, \boldsymbol{\epsilon}, \, \boldsymbol{\phi}_t
    \right]
    \right\|^2
    \right].
\end{eqnarray}
Each data point \(\mathbf{x}_i \sim \mathcal{D}\), \(i \in \{1, \dots, N\}\), is reused at different time steps with different noise samples \(\boldsymbol{\epsilon}\).

\subsection{Conditional Denoising Diffusion Probabilistic Model}
\label{cddpm}
A diffusion model generates random samples \(\mathbf{x} \sim p(\mathbf{x})\), without control over their characteristics. To sample from \(p(\mathbf{x}|\mathbf{c}_i)\), given a conditional input \(\mathbf{c}_i\), the conditioning is fed to the network that computes the mean of the reverse process:
\begin{eqnarray}
 q(\mathbf{z}_{t-1,\,i} |\mathbf{z}_{t,\,i},\mathbf{c}_i,\boldsymbol{\phi}_t) &\sim& \mathcal{N}(\mathbf{g}_t[\mathbf{z}_{t,\,i},\mathbf{c}_i,\boldsymbol{\phi}_t],\sigma_t^2\mathbf{I})  \quad \forall t \in \{T, \dots, 1\},
\end{eqnarray}
and the loss becomes
\begin{eqnarray}
\mathcal{L}(\boldsymbol{\phi}) =
\mathbb{E}_{\substack{
\mathbf{x}, \mathbf{c} \sim \mathcal{D}, \\
\boldsymbol{\epsilon} \sim \mathcal{N}(\mathbf{0}, \mathbf{I}), \\
t \sim \mathcal{U}(\{1, \dots, T\})
}} \left[
\left\|
\boldsymbol{\epsilon} -
\mathbf{g}_t\left[
\sqrt{\alpha_t} \, \mathbf{x} +
\sqrt{1 - \alpha_t} \, \boldsymbol{\epsilon}, \, \mathbf{c}, \, \boldsymbol{\phi}_t
\right]
\right\|^2
\right].
\end{eqnarray}
In this way, the model learns to associate each conditioning \(\mathbf{c}_i\) with samples \(\mathbf{x}_i \sim p(\mathbf{x}|\mathbf{c}_i)\). In this work, \(\mathbf{c}_i\) is the simulated state \(\mathbf{s}_i\).

%======================================================================
\section{Proposed method}
\begin{figure}
    \centering
    \begin{subfigure}[b]{0.8\linewidth}
        \centering
        \includegraphics[width=\linewidth]{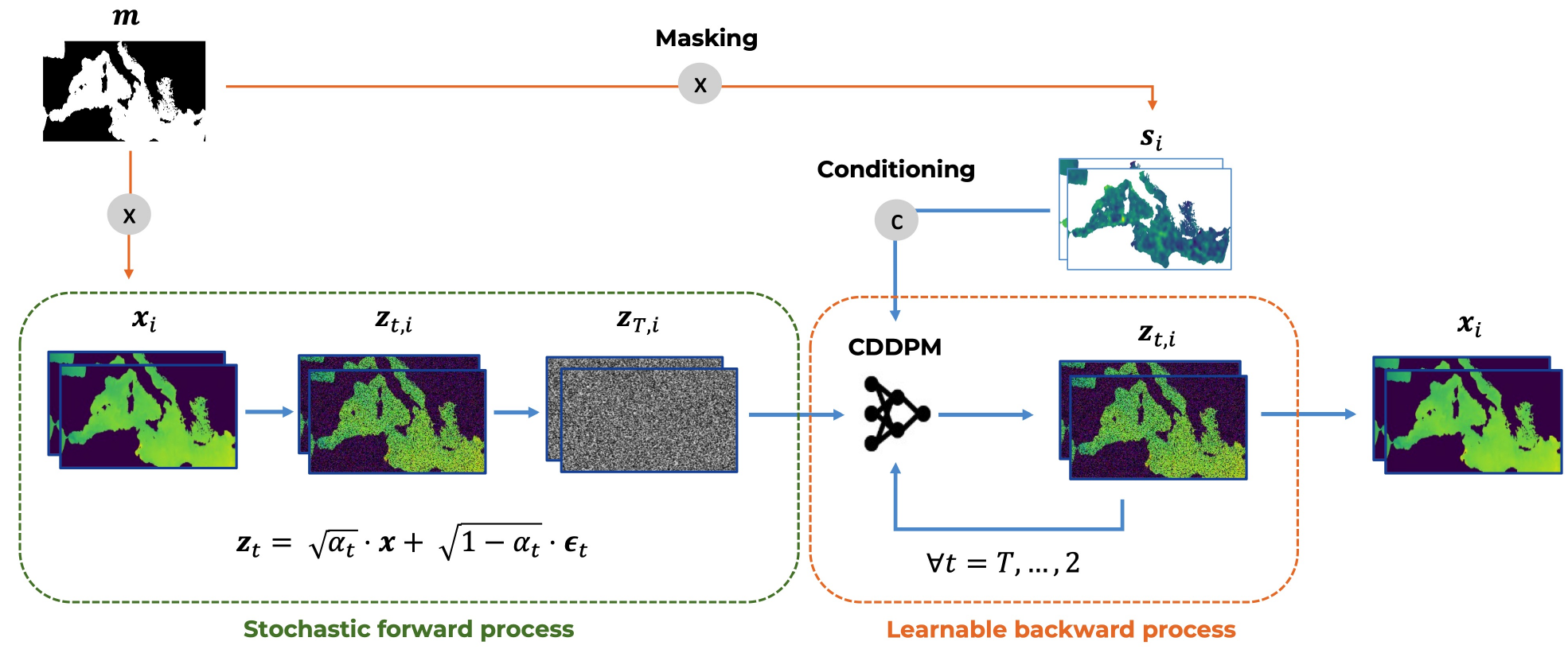}
        \caption{Training.}
        \label{img:training_schema}
    \end{subfigure}
    
    \vspace{0.5cm} % Spazio verticale opzionale tra le due immagini

    \begin{subfigure}[b]{0.8\linewidth}
        \centering
        \includegraphics[width=\linewidth]{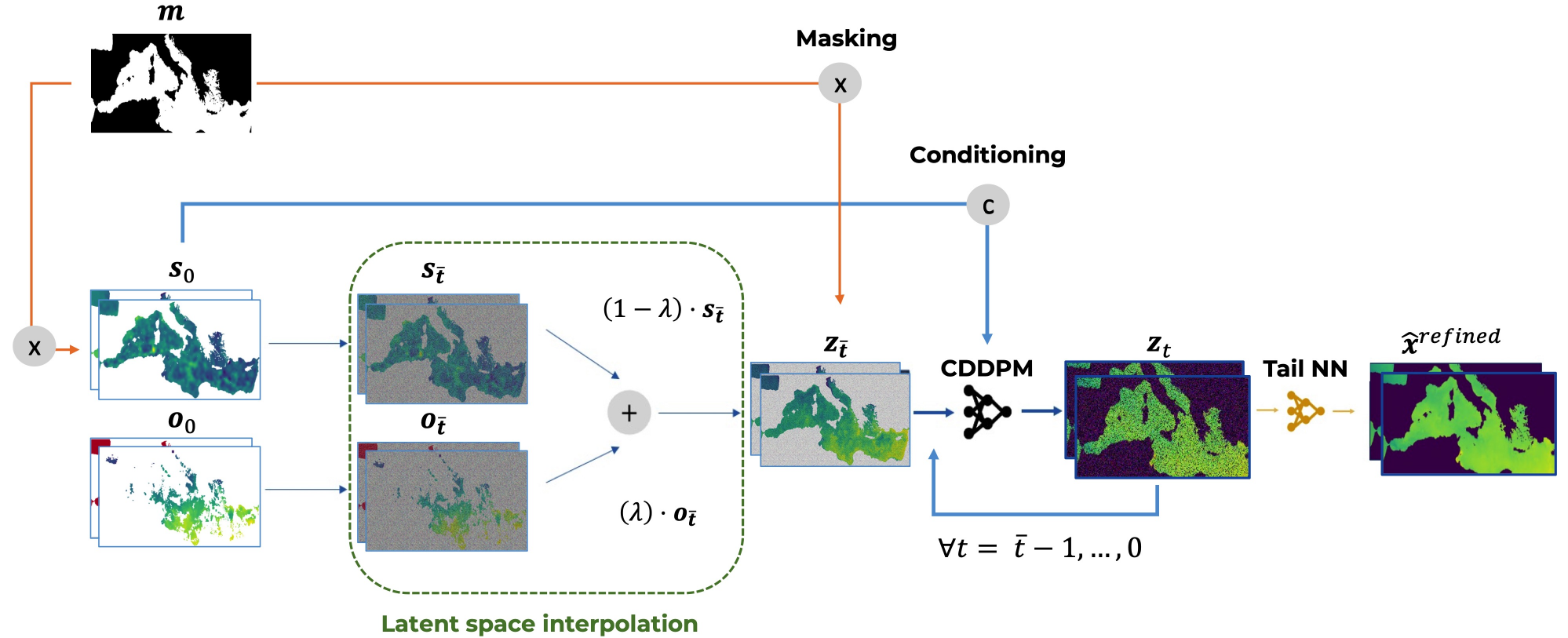}
        \caption{Data assimilation.}
        \label{img:infer_assimilation}
    \end{subfigure}
    \caption{Conceptual overview of CDDPM training (a) and of the proposed data assimilation approach (b). In the ROG configuration no observation is injected into the latent space.}
    \label{img:schema}
\end{figure}
The model generates daily states of sea surface temperature (SST), sea level anomaly (SLA) and sea surface salinity (SSS) conditioned on the simulation, so that it refines the current state rather than drawing an unconstrained sample. No DA is performed during training (Fig.~\ref{img:training_schema}): the model learns, jointly for all variables, the distribution of reanalysis states given the simulation, and thereby the systematic discrepancies between the two, which enables the reanalysis-oriented generation (ROG) of corrected states without observations. Assimilation is deferred to inference (Fig.~\ref{img:infer_assimilation}), which avoids interpolating sparse data during training and allows the observing system to change without retraining.

\subsection{Conditional training}
We denote by \(\mathbf{x}_i \in \mathbb{R}^{H \times W \times C}\) the reanalysis state at day $i$, where \(H\) and \(W\) are the dimensions of the grid and \(C\) the number of variables, and by \(\mathbf{s}_i\) the simulated state, used as conditioning input. Since ocean fields are not defined on land, we use a hard mask \(\mathbf{m} \in \{0,1\}^{H \times W}\), equal to 0 on land, applied to the noised sample before it enters the network, to the loss, $\ell = \|\mathbf{m}\odot(\mathbf{g}_t[\cdot]-\boldsymbol{\epsilon})\|^2/\|\mathbf{m}\|_1$, and to every intermediate state of the reverse process; in the simulation, land values are set to zero after standardisation. The model thus spends no capacity on land, and coastal points are not contaminated by noise generated over land (Alg.~\ref{alg:DMtraining_masked_cond}). The reanalysis $\mathbf{x}_i$ is the best available approximation of the true state (Section~\ref{probform}).

\begin{algorithm}
    \caption{Masked CDDPM - Training}
    \label{alg:DMtraining_masked_cond}
    \textbf{Input:} Target and conditional state \(\mathbf{x}_i,\mathbf{s}_i \in \mathbb{R}^{H \times W \times C}, \; i \in \{1 \dots N\}\), land hard mask $\mathbf{m}$;\\
    \textbf{Output:} Model parameters $\boldsymbol{\phi}_t$;
    \begin{algorithmic}[1]
        \Repeat
            \For{$i \in \mathcal{B}$} \Comment{For every training example index in batch}
                \State $t \sim \mathcal{U}(\{1, \dots, T\})$ \Comment{Sample random timestep}
                \State $\boldsymbol{\epsilon} \sim \mathcal{N}(\mathbf{0}, \mathbf{I})$ \Comment{Sample noise}
                \State $\ell_i = \left\| \mathbf{m}\odot\left(\mathbf{g}_t \left[ (\sqrt{\alpha_t} \mathbf{x}_i + \sqrt{1 - \alpha_t} \boldsymbol{\epsilon})\odot \mathbf{m}, \mathbf{s}_i, \boldsymbol{\phi} \right] - \boldsymbol{\epsilon}\right) \right\|^2$ \Comment{Loss on ocean points}
            \EndFor
            \State Accumulate losses for batch and take gradient step
        \Until{validation loss stops improving}
    \end{algorithmic}
\end{algorithm}

\subsection{Latent observation injection}
During inference, the reverse diffusion is initialized from a predefined latent variable instead of pure noise \cite{interp,meng2022sdedit}, into which we inject the observations. All variables are standardised with the statistics of the training years, so observations and states are dimensionless. Observations are provided on the model grid (Section~\ref{sec:dataset}): we denote by $\mathbf{O}$ the set of indices $(u,v,c)$ of grid point $(u,v)$ and variable $c$ observed on a given day, by $\mathbf{M}\in\{0,1\}^{H\times W\times C}$ the corresponding mask and by $\mathbf{o}$ the observations written on the grid (zero where missing). Given a step $\bar{t}$ and a weight $\lambda_c\in[0,1]$ per variable, simulation and observations are noised with the same noise sample $\boldsymbol{\epsilon}$ as in Eq.~\eqref{eq:dmforward}, $\mathbf{s}_{\bar t}=\sqrt{\alpha_{\bar t}}\mathbf{s}+\sqrt{1-\alpha_{\bar t}}\boldsymbol{\epsilon}$ and $\mathbf{o}_{\bar t}=\sqrt{\alpha_{\bar t}}\mathbf{o}+\sqrt{1-\alpha_{\bar t}}\boldsymbol{\epsilon}$, and blended where observations exist:
\begin{equation}
    \mathbf{z}_{\bar{t}}(u,v,c) =
    \begin{cases}
        \lambda_c \cdot \mathbf{o}_{\bar{t}}(u,v,c) + (1 - \lambda_c) \cdot \mathbf{s}_{\bar{t}}(u,v,c), & \text{if } (u,v,c) \in \mathbf{O}, \\
    \mathbf{s}_{\bar{t}}(u,v,c), & \text{otherwise,}
    \end{cases}
    \label{eq:interp}
\end{equation}
Where $\mathbf{M}=\mathbf{0}$ the latent state is the noised simulation, and the reverse process, run from $\bar t$ to 0 (Alg.~\ref{alg:DMsample_masked_cond_da}), propagates the information to the rest of the domain; unobserved variables (SSS) are updated through the joint denoising of all channels. Without observations ($\lambda_c=0$) the procedure reduces to ROG, and $\bar t = 0$ returns the blended state without diffusion (direct insertion). A larger $\bar t$ gives the prior more freedom to spread the information but attenuates the starting state; a smaller $\bar t$ keeps the output close to the inputs, at the risk of discontinuities around isolated observations.

\begin{algorithm}
    \caption{Masked CDDPM - Data Assimilation (ROG: no observations, $\lambda_c=0$)}
    \label{alg:DMsample_masked_cond_da}
    \textbf{Input:} Model $\mathbf{g}_t[\cdot, \cdot, \boldsymbol{\phi}_t]$, tail network $\mathbf{r}[\cdot, \boldsymbol{\theta}]$, land mask $\mathbf{m}$, simulation $\mathbf{s}$, gridded observations $\mathbf{o}$ and mask $\mathbf{M}$, weights $\boldsymbol{\Lambda}$ (diagonal, with $\lambda_c$ on the elements of variable $c$, Section~\ref{subsec:bayesian_interpretation}), step $\bar t$, ensemble size $N_e$;\\
    \textbf{Output:} Ensemble $\{\hat{\mathbf{x}}^{(k)}\}_{k=1}^{N_e}$ and its mean;
    \begin{algorithmic}[1]
        \For{$k = 1 \dots N_e$}
        \State $\boldsymbol{\epsilon} \sim \mathcal{N}(\mathbf{0}, \mathbf{I})$ \Comment{same noise for $\mathbf{s}$ and $\mathbf{o}$}
        \State $\mathbf{s}_{\bar{t}} = \sqrt{\alpha_{\bar{t}}} \, \mathbf{s} + \sqrt{1-\alpha_{\bar{t}}} \, \boldsymbol{\epsilon}$, \quad $\mathbf{o}_{\bar{t}} = \sqrt{\alpha_{\bar{t}}} \, \mathbf{o} + \sqrt{1-\alpha_{\bar{t}}} \, \boldsymbol{\epsilon}$
        \State $\mathbf{z}_{\bar{t}} = \mathbf{m}\odot\left[\mathbf{s}_{\bar t} + \boldsymbol{\Lambda}\mathbf{M}(\mathbf{o}_{\bar{t}} - \mathbf{s}_{\bar{t}})\right]$ \Comment{Latent injection, Eq.~\eqref{eq:interp}}
        \For{$t = \bar{t} \dots 1$}
            \State $\mathbf{z}_{t-1} = \mathbf{m}\odot\left[\frac{1}{\sqrt{1 - \beta_t}} \mathbf{z}_t - \frac{\beta_t}{\sqrt{1 - \alpha_t} \sqrt{1 - \beta_t}} \mathbf{g}_t[\mathbf{z}_t, \mathbf{s},\boldsymbol{\phi}_t] + \sigma_t \boldsymbol{\epsilon}_t\right]$, \; $\boldsymbol{\epsilon}_t\sim\mathcal{N}(\mathbf{0},\mathbf{I})$, $\sigma_1=0$
        \EndFor
        \State $\hat{\mathbf{x}}^{(k)} = \mathbf{z}_0$, \quad optionally $\hat{\mathbf{x}}^{(k)} \leftarrow \mathbf{r}[\hat{\mathbf{x}}^{(k)}, \boldsymbol{\theta}]$ \Comment{Tail network}
        \EndFor
    \end{algorithmic}
\end{algorithm}

\subsection{Statistical interpretation of $\lambda$ and $\bar t$}
\label{subsec:bayesian_interpretation}

The main result of this section is that the proposed latent injection reproduces the BLUE under specific conditions, namely uncorrelated background and observation errors, and that the reverse diffusion can then be interpreted as an extension of it, since the learned prior plays the role of the spatial and cross-variable error correlations that the BLUE would require in the off-diagonal elements of the background-error covariance matrix. We derive this result in three steps. Fields are written as vectors of $n=H\,W\,C$ elements, so that $\mathbf{s},\mathbf{o},\boldsymbol{\epsilon},\mathbf{z}_{\bar t}\in\mathbb{R}^n$. The mask and the weights are regarded as diagonal $n\times n$ matrices, $\mathbf{M}=\mathrm{diag}(m_1,\dots,m_n)$, with $m_k=1$ if element $k$ is observed and $m_k=0$ otherwise, and $\boldsymbol{\Lambda}=\mathrm{diag}(\lambda_{c(1)},\dots,\lambda_{c(n)})$, where $c(k)$ is the variable of element $k$, so that the scalar weight $\lambda_c$ is repeated on all the elements of variable $c$.

First, the injection is the forward-noising of a pointwise BLUE. In matrix form, Eq.~\eqref{eq:interp} reads $\mathbf{z}_{\bar t}=(\mathbf{I}-\boldsymbol{\Lambda}\mathbf{M})\,\mathbf{s}_{\bar t}+\boldsymbol{\Lambda}\mathbf{M}\,\mathbf{o}_{\bar t}$, since $\boldsymbol{\Lambda}\mathbf{M}$ is zero at unobserved elements and equal to $\lambda_c$ at observed ones. Substituting $\mathbf{s}_{\bar t}$ and $\mathbf{o}_{\bar t}$ gives
\begin{equation}
\begin{aligned}
\mathbf{z}_{\bar t} &= (\mathbf{I}-\boldsymbol{\Lambda}\mathbf{M})\big(\sqrt{\alpha_{\bar t}}\,\mathbf{s}+\sqrt{1-\alpha_{\bar t}}\,\boldsymbol{\epsilon}\big)+\boldsymbol{\Lambda}\mathbf{M}\big(\sqrt{\alpha_{\bar t}}\,\mathbf{o}+\sqrt{1-\alpha_{\bar t}}\,\boldsymbol{\epsilon}\big)\\
&= \sqrt{\alpha_{\bar t}}\,\big[\mathbf{s}+\boldsymbol{\Lambda}\mathbf{M}(\mathbf{o}-\mathbf{s})\big]+\sqrt{1-\alpha_{\bar t}}\,\big[(\mathbf{I}-\boldsymbol{\Lambda}\mathbf{M})+\boldsymbol{\Lambda}\mathbf{M}\big]\,\boldsymbol{\epsilon},
\end{aligned}
\label{eq:steps}
\end{equation}
where the matrix multiplying $\boldsymbol{\epsilon}$ is the identity because the two terms share the same noise sample. Hence,
\begin{equation}
\mathbf{z}_{\bar t} = \sqrt{\alpha_{\bar t}}\,\tilde{\mathbf{x}} + \sqrt{1-\alpha_{\bar t}}\,\boldsymbol{\epsilon},
\qquad
\tilde{\mathbf{x}} = \mathbf{s} + \boldsymbol{\Lambda}\mathbf{M}\,(\mathbf{o}-\mathbf{s}),
\label{eq:analysis}
\end{equation}
i.e.\ $\mathbf{z}_{\bar t}$ is distributed exactly as the forward process of Eq.~\eqref{eq:dmforward} started from the pointwise BLUE $\tilde{\mathbf{x}}$, as the states seen by the network during training. We call $\tilde{\mathbf{x}}$ an estimate rather than an analysis, since the final analysis is the output of the reverse diffusion started from $\mathbf{z}_{\bar t}$.

The noise $\boldsymbol{\epsilon}$ and the errors of the simulation and of the observations play entirely different roles. The errors are the differences between $\mathbf{s}$ or $\mathbf{o}$ and the true state: they are contained in the signal term $\tilde{\mathbf{x}}$, are assumed independent, as in the BLUE, and enter only through the weights $\boldsymbol{\Lambda}$, as shown below. The noise $\boldsymbol{\epsilon}$ is instead the artificial noise of the diffusion process: it carries no information on these errors and only sets the position of $\mathbf{z}_{\bar t}$ along the forward process. Sharing it therefore does not imply correlated background and observation errors, and it is required for $\mathbf{z}_{\bar t}$ to be a valid sample at step $\bar t$. The equivalence with the BLUE derived below thus concerns the signal term, while the noise term is the one prescribed by the diffusion process.

Second, under uncorrelated errors, $\tilde{\mathbf{x}}$ is exactly a BLUE. The BLUE is the linear unbiased estimate of minimum error variance: optimal interpolation (OI) computes it explicitly with a prescribed background-error covariance, usually built from correlation functions that decay with distance, and 3DVar obtains the same estimate by minimising a quadratic cost function \cite{Kalnay_2002}. In this framework, the $m=|\mathbf{O}|$ observations of a day are collected in a vector $\mathbf{y}\in\mathbb{R}^m$, related to the true state $\mathbf{s}^*$ by $\mathbf{y}=\mathbf{H}\mathbf{s}^*+\boldsymbol{\varepsilon}^o$, where the observation operator $\mathbf{H}\in\{0,1\}^{m\times n}$ has a single one in each row, at the position of an observed element, and the observation error $\boldsymbol{\varepsilon}^o$ has covariance $\mathbf{R}$. Given the background $\mathbf{s}$, with error covariance $\mathbf{B}$, the BLUE, i.e.\ the analysis of OI and 3DVar, is
\begin{equation}
\mathbf{x}^{\mathrm{BLUE}}=\mathbf{s}+\mathbf{K}(\mathbf{y}-\mathbf{H}\mathbf{s}),
\qquad
\mathbf{K}=\mathbf{B}\mathbf{H}^\top(\mathbf{H}\mathbf{B}\mathbf{H}^\top+\mathbf{R})^{-1}.
\label{eq:gain}
\end{equation}
Eqs.~\eqref{eq:analysis} and \eqref{eq:gain} have the same structure, the background plus a weighted observation-minus-background difference. Since $\mathbf{H}\mathbf{s}$ extracts the background at the observed elements and $\mathbf{H}^\top$ writes a vector of $m$ values on the grid with zeros elsewhere, $\mathbf{H}^\top\mathbf{y}=\mathbf{o}$ and $\mathbf{H}^\top\mathbf{H}=\mathbf{M}$, so that the innovation written on the grid is the masked difference of the injection, $\mathbf{H}^\top(\mathbf{y}-\mathbf{H}\mathbf{s})=\mathbf{M}(\mathbf{o}-\mathbf{s})$, as $\mathbf{o}$ is zero at unobserved elements. If $\mathbf{B}$ and $\mathbf{R}$ are diagonal, with variances $\sigma_{b,c}^2$ and $\sigma_{o,c}^2$ for variable $c$, $\mathbf{H}\mathbf{B}\mathbf{H}^\top+\mathbf{R}$ contains the total error variance of each observation and $\mathbf{B}\mathbf{H}^\top$ the background error variance at the observed element only, so that each innovation is weighted by the ratio of the two and written at its own element, $\mathbf{K}=\boldsymbol{\Lambda}\mathbf{H}^\top$, and
\begin{equation}
\mathbf{x}^{\mathrm{BLUE}}=\mathbf{s}+\boldsymbol{\Lambda}\mathbf{H}^\top(\mathbf{y}-\mathbf{H}\mathbf{s})=\mathbf{s}+\boldsymbol{\Lambda}\mathbf{M}(\mathbf{o}-\mathbf{s})=\tilde{\mathbf{x}},
\qquad
\lambda_c=\frac{\sigma_{b,c}^2}{\sigma_{b,c}^2+\sigma_{o,c}^2}.
\label{eq:lambda}
\end{equation}
Under diagonal $\mathbf{B}$ and $\mathbf{R}$, the injection is therefore exactly a BLUE: $\boldsymbol{\Lambda}\mathbf{M}$ is its gain written on the grid, $\mathbf{K}\mathbf{H}$, and $\lambda_c$ can be interpreted as the fraction of background error variance of variable $c$, which tends to 1 when the observations are much more accurate than the background ($\sigma_{o,c}\ll\sigma_{b,c}$) and equals 0.5 when the two errors are equal. This interpretation assumes uncorrelated errors with known variances; in practice, $\lambda_c$ is selected empirically (Section~\ref{subsec:selection}), so it is an effective weight that also absorbs errors not described by this model rather than an estimate of the actual error variances.

Third, the reverse diffusion can be interpreted as an extension of the BLUE beyond diagonal $\mathbf{B}$. With correlated background errors, $\mathbf{B}$ has non-zero off-diagonal elements and $\mathbf{B}\mathbf{H}^\top$ is non-zero also at unobserved elements: each observation then corrects the background also at the nearby points and in the other variables whose errors are correlated with it, correlations that OI prescribes through analytical functions and 3DVar through covariance operators. In the proposed method, $\tilde{\mathbf{x}}$ changes only the observed elements, and this spreading is provided by the reverse diffusion, which transports $\mathbf{z}_{\bar t}$ towards states that are likely under the learned distribution $p(\mathbf{x}\mid\mathbf{s})$, i.e.\ a learned, flow-dependent and multivariate projection, as in SDEdit \cite{meng2022sdedit}. The proposed method thus keeps the BLUE as its starting point and lets the learned prior play the role of the prescribed off-diagonal elements of $\mathbf{B}$, while $\bar t$ controls how far this projection can move from the BLUE.

The equivalence with the BLUE therefore holds only for the starting point of the reverse process, and the procedure is not an exact posterior sampler: the observations act only through the initial state, whereas exact conditioning requires likelihood guidance \cite{chung2023dps,rozet2023sda} or re-injection at every step \cite{lugmayr2022repaint,diffDA}, which is more expensive and is included as a baseline. Correlated, representativeness and referencing errors of along-track altimetry are not modelled and are absorbed in $\lambda_\mathrm{SLA}$, and $\lambda_c$ and $\bar t$ are estimated on independent data (Section~\ref{subsec:selection}).

\subsection{Model architecture}
\label{subsec:arch}

\begin{figure}
    \centering
    \includegraphics[width=\linewidth]{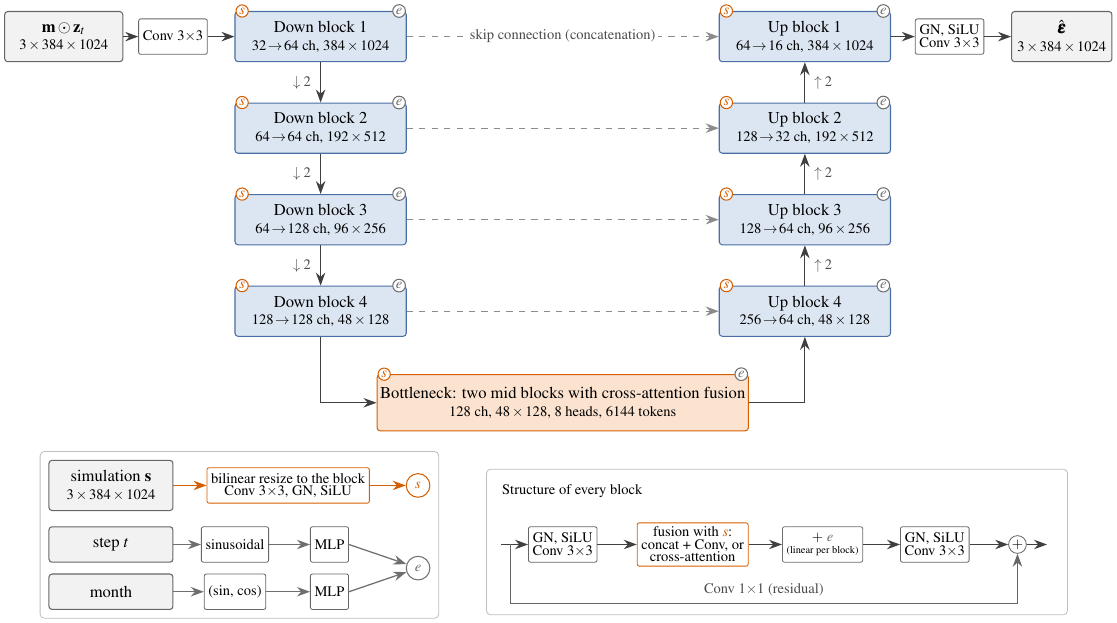}
    \caption{Architecture of the CDDPM. }
    \label{img:architecture}
\end{figure}

The CDDPM is a conditional U-Net \cite{ronneberger2015unet} with four resolution levels and a bottleneck (Fig.~\ref{img:architecture}). Each level contains a residual block (group normalisation, SiLU and $3\times3$ convolutions), the fusion with the simulation, the addition of the diffusion-step and month embeddings (sinusoidal features followed by a multilayer perceptron, MLP), and a second residual block; down- and up-sampling use strided and transposed convolutions. The simulation is resized to each level and encoded by a convolution; it is fused by concatenation and convolution in the encoder and decoder \cite{cddpm1} and by multi-head cross-attention (8 heads) in the bottleneck \cite{cddpm2}, with queries from the noisy state and keys and values from the simulation. The proposed CDDPM has 32, 64, 64 and 128 channels at the four levels and 128 in the bottleneck (4.2 M parameters). A compact version with half the channels (CDDPM-XS, 1.1 M) and a larger one (CDDPM-L, 30.2 M) are used to assess the effect of the size (Section~\ref{subsec:sensitivity}). All models use $T=1000$ steps with a linear schedule from $\beta_1=10^{-4}$ to $\beta_T=0.02$ \cite{ddpm}, AdamW (learning rate $10^{-4}$, 2000 warm-up steps, batch size 8, bfloat16 precision) and an exponential moving average of the weights (decay 0.9999); training stops when the validation loss has not improved by 1\% for 100 epochs. Inference uses the DDPM sampler with $N_e=10$ members, and deterministic scores are computed on the ensemble mean.

\subsection{Tail network}
\label{subsec:tn}
An optional convolutional tail network (TN) \(\mathbf{r}[\cdot,\boldsymbol{\theta}]\) \cite{tn1,tn2} refines the observed variables towards gridded, gap-free satellite products (Level 4, L4). It is a residual U-Net with about 1 M parameters, trained with a mean squared error (MSE) loss to map the CDDPM ensemble mean to the L4 field of the same day, without seeing any observation. Since L4 products are optimal interpolations, i.e.\ BLUEs with prescribed covariances, of the Level 3 (L3) observations that are assimilated, the TN is a statistical post-processing towards the L4 product (Section~\ref{subsec:physics}). It is therefore not part of the assimilation and is not required by the proposed method: it trades physical consistency for agreement with the L4 products, a trade-off quantified in Section~\ref{subsec:physics} and Table~\ref{tab:tn}, and its results are reported separately as CDDPM+TN.

%======================================================================
\section{Experimental setup}
\label{sec:setup}

\subsection{Data}
\label{sec:dataset}
We use daily fields over the Mediterranean Sea at \( \frac{1}{24}^\circ \) (384$\times$1024 points). The conditioning is a free-running simulation of the Nucleus for European Modelling of the Ocean (NEMO) and the target is the Mediterranean reanalysis (MEDREA24) \cite{ReaHR,coppini2023}, produced by the same model with the variational DA system OceanVar (CMCC Foundation, Copernicus Marine Service). SLA is obtained from the sea surface height by removing the Mean Dynamic Topography \cite{ReaHR}, and its domain mean is removed before verification. The assimilated L3 data are the daily cloud-affected Copernicus SST retrievals, mapped to the grid by nearest neighbour, and the along-track SLA of all altimetry missions (DUACS) pre-processed for MEDREA24, aligned with the model reference by a constant offset; the references are the gridded L4 Copernicus products\footnote{\url{https://data.marine.copernicus.eu/products?facets=areas\%7EMediterranean+Sea}}. Daily salinity products are not available, so SSS is never assimilated and is verified against MEDREA24, as is the surface potential density $\sigma_0$ (UNESCO EOS-80), a cross-variable diagnostic.

The NEMO simulation, MEDREA24 and the satellite products required by our pipeline are jointly available, without gaps, only for 2009--2019, since the data of the other years are incomplete; we therefore use the whole period and withhold its first and last years for testing. All networks are trained on 2010--2017, with 2018 for early stopping; normalisation, climatology and thresholds for extremes use the training years. The two test years are 2009, with SST and SLA L3 assimilated, and 2019, with no SLA L3 in our archive, which also tests an altered observing system. All parameters and the TN follow a cross-year scheme: those applied to 2009 are selected, or trained, on 2019 and vice-versa. No better separation was possible with the available data: the second test year and the early-stopping year already reduce the training set to eight of the eleven available years, and withholding a further year for tuning would have reduced it by one eighth, which would be expected to degrade networks that are trained on a limited record. The early-stopping year 2018 was not used for tuning either, since the networks are selected on it and it is adjacent to the test year 2019. L4 products interpolate the same L3 observations, so the verification at observed points is not fully independent of the assimilated data, and we also report errors at unobserved points (Section~\ref{subsec:metrics}); MEDREA24 assimilates the same L3 data and in situ profiles, so it is a strong reference that has seen more data than any learned method.

\subsection{Compared methods}
\label{subsec:baselines}

All methods use the same days and observations, and the learned baselines the same training data (Table~\ref{tab:methods}). NEMO is the background and MEDREA24 the operational reanalysis. Direct insertion uses the pointwise BLUE of Eq.~\eqref{eq:analysis} as final field. OI computes the BLUE of Eq.~\eqref{eq:gain} with a univariate $\mathbf{B}$ whose correlations are Gaussian functions of distance, with length scale and variance ratio selected per variable; direct insertion and OI are thus BLUEs with diagonal and with prescribed spatial covariances, respectively, whereas the proposed CDDPM learns the spreading of the observations. UNet-BC is a residual U-Net trained to map NEMO to MEDREA24 without observations. DiffDA \cite{diffDA} uses the same trained network as the CDDPM, so that the comparison isolates the way observations are introduced; it starts from pure noise and re-imposes the noised observations after every reverse step (RePaint, \cite{lugmayr2022repaint}). The computational cost of the methods is discussed in Section~\ref{subsec:sensitivity}.

\begin{table}
\centering
\caption{Compared methods.}
\label{tab:methods}
\small
\begin{tabular}{llccc}
\toprule
Method & Type & Obs. & Trained & Ensemble \\
\midrule
NEMO & free simulation (background) & -- & -- & no \\
MEDREA24 & operational 3DVar reanalysis & L3 + in situ & -- & no \\
Direct insertion & BLUE, diagonal $\mathbf{B}$, Eq.~\eqref{eq:analysis} & L3 & -- & no \\
OI & BLUE, univariate Gaussian $\mathbf{B}$, Eq.~\eqref{eq:gain} & L3 & -- & no \\
UNet-BC & learned bias correction & -- & yes & no \\
DiffDA & re-injection at every step from $T$ & L3 & yes & yes \\
CDDPM (proposed) & latent injection at $\bar t$ & L3 & yes & yes \\
CDDPM+TN (post-processing) & CDDPM + tail network & L3 & yes & yes \\
\bottomrule
\end{tabular}
\end{table}

\subsection{Metrics}
\label{subsec:metrics}
 
For each day, let $\hat{x}^{(k)}_j$, $k=1,\dots,N_e$, be the value of the $k$-th ensemble member at grid point $j$, $\bar{x}_j=\frac{1}{N_e}\sum_k \hat{x}^{(k)}_j$ the ensemble mean and $x^{\mathrm{ref}}_j$ the reference; deterministic methods have $N_e=1$. Scores are computed on each day over a set $\Omega$ of ocean points and then averaged over the days of the test years. Three sets are used: the whole domain; the unobserved points, i.e.\ those without L3 observations on that day; and the extreme points. For SST and SSS, a training climatology is first fitted at each grid point (mean plus three annual harmonics on 2010--2017), and the anomaly is the difference between the reference and this climatology; the extreme points of a day are those whose anomaly is below the 10th or above the 90th percentile of the anomalies of the same grid point in the training years, i.e.\ unusually cold or warm, and unusually fresh or salty, waters. The surface potential density $\sigma_0$ is the density of sea water computed from SST and SSS with the UNESCO EOS-80 equation of state \cite{millero1981international} at zero pressure, minus 1000\,kg\,m$^{-3}$ (e.g.\ $\sigma_0=28.5$ for a density of 1028.5\,kg\,m$^{-3}$). It measures whether temperature and salinity are corrected consistently, since errors in the two variables can compensate or add up in density. Its extreme points are the 10\% densest points of each day, where dense waters form and density errors matter most. Accuracy is measured by:
\begin{equation}
\mathrm{MAE} = \frac{1}{|\Omega|}\sum_{j\in\Omega} \big|\bar x_j - x^{\mathrm{ref}}_j\big|, \qquad
\mathrm{CRPS} = \frac{1}{|\Omega|}\sum_{j\in\Omega}\Big[\frac{1}{N_e}\sum_{k}\big|\hat{x}^{(k)}_j - x^{\mathrm{ref}}_j\big| - \frac{1}{2N_e(N_e-1)}\sum_{k,l}\big|\hat{x}^{(k)}_j - \hat{x}^{(l)}_j\big|\Big],
\end{equation}
the second being the fair continuous ranked probability score \cite{gneiting2007strictly,ferro2014fair}, which reduces to the MAE for $N_e=1$, when the second term is omitted. The calibration of the ensembles, i.e.\ whether their spread represents the actual error, is measured in two ways. The first is the spread--skill ratio \cite{fortin2014spread}
\begin{equation}
\mathrm{SSR} = \frac{\Big(\frac{N_e+1}{N_e}\,\frac{1}{|\Omega|}\sum_{j\in\Omega}\mathrm{Var}_k\big(\hat{x}^{(k)}_j\big)\Big)^{1/2}}{\mathrm{RMSE}},
\qquad
\mathrm{RMSE}=\Big(\frac{1}{|\Omega|}\sum_{j\in\Omega}\big(\bar x_j - x^{\mathrm{ref}}_j\big)^2\Big)^{1/2},
\end{equation}
where $\mathrm{Var}_k(\hat{x}^{(k)}_j)=\frac{1}{N_e-1}\sum_k(\hat{x}^{(k)}_j-\bar x_j)^2$ is the variance of the members at point $j$ and RMSE is the root mean square error of the ensemble mean. The factor $(N_e+1)/N_e$ accounts for the finite ensemble, whose mean has a sampling error. If the reference behaves like one more member, the spread equals the error and $\mathrm{SSR}=1$; $\mathrm{SSR}<1$ indicates an under-dispersive ensemble, whose spread underestimates the error. The second is the coverage \cite{hamill2001interpretation}, i.e.\ the fraction of points where the reference lies between the smallest and the largest member, which corresponds to the two outer bins of the rank histogram. If the reference and the $N_e$ members are drawn from the same distribution, the reference is the smallest or the largest of these $N_e+1$ values with probability $2/(N_e+1)$, so the nominal coverage is $(N_e-1)/(N_e+1)$, i.e.\ 81.8\% for $N_e=10$.

Physical consistency is assessed on single fields $x$, i.e.\ one member for the ensemble methods, because the ensemble mean is smoother than any individual state. Each diagnostic is compared with the same quantity computed on the reference $x^{\mathrm{ref}}$, so that the target value is 1 for ratios and 0 for biases.
The small-scale variability is measured by the zonal power spectral density (PSD), as commonly done to assess the effective resolution of gridded ocean products \cite{ballarotta2019resolutions}, computed along the grid rows on segments of 128 points, from which the linear trend is removed and to which a Hann window is applied to limit spectral leakage; $\mathrm{PSD}_{<50}$ is the ratio between the energy of $x$ and that of $x^{\mathrm{ref}}$ at wavelengths below 50\,km, so that values below 1 indicate smoothing and values above 1 excess small-scale energy or noise.
The sharpness of the fields is measured by the ratio of the mean gradient magnitude $\langle|\nabla x|\rangle$, where $\langle\cdot\rangle$ is the mean over the ocean points and $\nabla x$ is computed by centred finite differences, and their overall variability by the ratio of the spatial standard deviations.
Fronts are defined, as in gradient-based front detection \cite{belkin2009algorithm}, as the points where $|\nabla x|$ exceeds the 90th percentile of $|\nabla x^{\mathrm{ref}}|$ on the same day; a front point of $x$ is counted as correct if a front point of $x^{\mathrm{ref}}$ lies within one grid point, and the F1 score is the harmonic mean of the fraction of detected fronts that are correct (precision) and of the fraction of reference fronts that are detected (recall), equal to 1 for a perfect match.
The upper tail is measured by the bias $P_{99}(x)-P_{99}(x^{\mathrm{ref}})$, where $P_{99}$ is the 99th percentile of the field over the domain.
For SLA, denoted by $\eta$, the dynamical consistency is measured through the geostrophic velocities \cite{pujol2016duacs} $u_g=-\frac{g}{f_c}\partial_y\eta$ and $v_g=\frac{g}{f_c}\partial_x\eta$, where $g$ is the gravitational acceleration and $f_c$ the Coriolis parameter, i.e.\ the surface currents in balance with the sea level gradients: we compute the ratio of their kinetic energy $\frac12\langle u_g^2+v_g^2\rangle$, which measures the intensity of the mesoscale circulation, and the ratio of the standard deviation of the relative vorticity $\zeta=\partial_x v_g-\partial_y u_g$, which measures the intensity of eddies and of the small-scale circulation.

The confidence intervals of all scores use a moving-block bootstrap \cite{kunsch1989jackknife} over days: since errors on consecutive days are correlated, the test period is resampled with replacement in blocks of 7 consecutive days, 2000 times, and the 95\% interval is given by the 2.5th and 97.5th percentiles of the resampled means.

\subsection{Selection of $\bar t$ and $\lambda$}
\label{subsec:selection}
The parameters $\bar t \in\{50,\dots,500\}$ and $\lambda_c\in\{0,0.2,\dots,1\}$ are selected on a grid evaluated every 7 days with 3 members: $\bar t$, common to all variables, minimises the sum of the normalised MAEs of SST, SLA and SSS, and $\lambda_c$ is chosen per variable, with the cross-year scheme. Both years lead to $\bar t=400$ and $\lambda_\mathrm{SST}=1$, with $\lambda_\mathrm{SLA}$ between 0.4 and 0.8, so that the values tuned on the evaluated year itself would have been the same; $\lambda_\mathrm{SLA}$ differs between the years, but the SLA error varies by less than 1\% over its whole range (Section~\ref{subsec:sensitivity}).

%======================================================================
\section{Results}
\label{sec:results}

\subsection{Reanalysis-Oriented Generation}
\label{subsec:rog}
\begin{figure}
    \centering
    \includegraphics[width=0.85\linewidth]{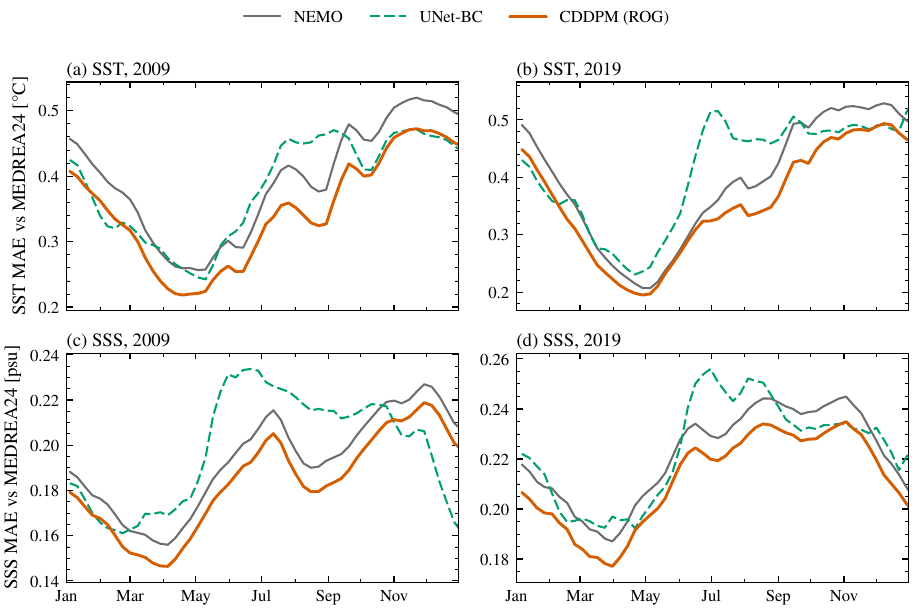}
    \caption{ROG: daily MAE against MEDREA24 (weekly running mean).}
    \label{fig:rog_ts}
\end{figure}

\begin{figure}
    \centering
    \includegraphics[width=\linewidth]{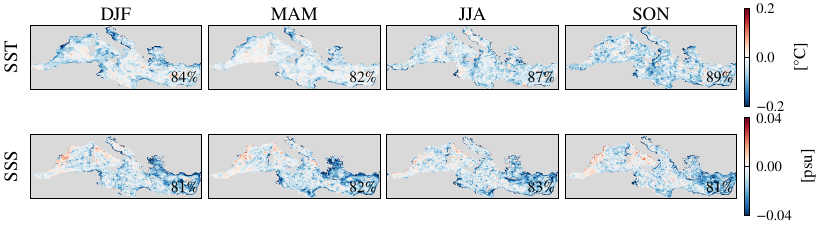}
    \caption{ROG: seasonal absolute error of CDDPM minus that of NEMO, against MEDREA24 (blue: CDDPM better). The number in each panel is the share of ocean points where the CDDPM is better.}
    \label{fig:rog_maps}
\end{figure}

In ROG the reverse process starts from the simulation noised at $\bar t=150$, without observations, and is compared with UNet-BC, the deterministic bias correction trained on the same pairs (Table~\ref{tab:rog}). ROG reduces the SST error of NEMO by 12\% in 2009 and 9\% in 2019 and the SSS error by 5\% and 4\%, while the SLA error is practically unchanged ($-1\%$). UNet-BC reduces the SLA error by 17\%, but changes the SST and SSS errors only by $-3$ to $+5\%$ and degrades both in summer, when the ROG gain is largest (Fig.~\ref{fig:rog_ts}). The improvement is spatially widespread (Fig.~\ref{fig:rog_maps}): the error of the proposed CDDPM is smaller than that of NEMO on 82--89\% of the ocean points for SST and 81--83\% for SSS, with the largest gains along the coasts and in the eastern basin. ROG removes part of the systematic error of the simulation where no observations are available.

\begin{table}
\centering
\caption{ROG: MAE against MEDREA24. Best value of each column in bold.}
\label{tab:rog}
\small
\resizebox{\linewidth}{!}{%
\begin{tabular}{lcccccc}
\toprule
 & \multicolumn{2}{c}{SST [$^\circ$C]\dn} & \multicolumn{2}{c}{SLA [cm]\dn} & \multicolumn{2}{c}{SSS [psu]\dn} \\
\cmidrule(lr){2-3}\cmidrule(lr){4-5}\cmidrule(lr){6-7}
Method & 2009 & 2019 & 2009 & 2019 & 2009 & 2019 \\
\midrule
NEMO & 0.393 & 0.391 & 3.01 & 3.35 & 0.193 & 0.222 \\
UNet-BC & 0.383 ($-$3\%) & 0.410 (+5\%) & \best{2.50 ($-$17\%)} & \best{2.79 ($-$17\%)} & 0.198 (+3\%) & 0.223 (+1\%) \\
CDDPM (ROG, proposed) & \best{0.346 ($-$12\%)} & \best{0.356 ($-$9\%)} & 2.96 ($-$1\%) & 3.31 ($-$1\%) & \best{0.183 ($-$5\%)} & \best{0.212 ($-$4\%)} \\
\bottomrule
\end{tabular}}
\end{table}

\subsection{Data assimilation}
\label{subsec:da}

For SST, all assimilation methods improve on NEMO by 22--35\% (Table~\ref{tab:main}). The proposed CDDPM reduces the MAE by 25\%, matching MEDREA24, with the lowest CRPS of all methods ($0.319\,^\circ$C, $-42\%$), and by 24\% at unobserved points, more than OI (20\%), which suggests that there the spreading learned by the reverse diffusion is more effective than the Gaussian correlations prescribed in the BLUE of OI. DiffDA has the lowest deterministic SST error ($0.356\,^\circ$C), and OI is 7\% better than the CDDPM in MAE but provides no uncertainty. For SLA, the analyses based on the sparse along-track data alone change the NEMO error by less than 4\%, while the TN, a post-processing trained towards the L4 product used as reference, reduces it by 34--35\% in both years (Table~\ref{tab:years}), also in 2019 without SLA observations, making CDDPM+TN the SLA estimate closest to L4, closer than MEDREA24 (3.30 vs 4.47\,cm). This gain is therefore a result of the post-processing towards L4 rather than of the assimilation, and it comes at the cost of physical consistency, as shown in Section~\ref{subsec:physics} and Table~\ref{tab:tn}.

\begin{figure}
    \centering
    \includegraphics[width=0.85\linewidth]{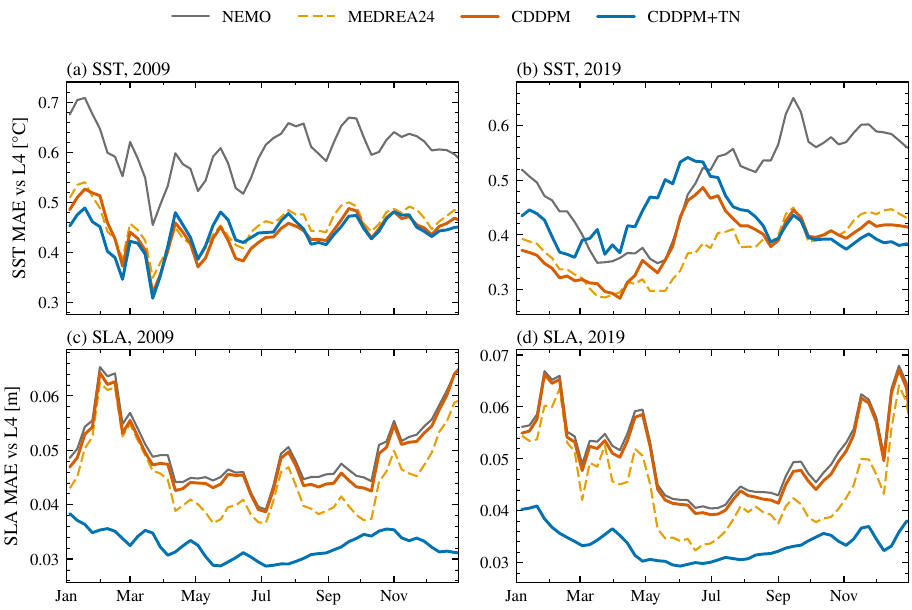}
    \caption{Daily MAE against L4 (weekly running mean).}
    \label{fig:timeseries}
\end{figure}

The largest gains are on the unobserved salinity: the proposed CDDPM reduces the SSS error by 16\%, the best result (DiffDA: 1\%), its CRPS by 33\% (the lowest of all methods) and the error on salinity extremes by 40\%, whereas UNet-BC and DiffDA more than double the extreme errors. The univariate analyses (direct insertion and OI, whose $\mathbf{B}$ has no cross-variable terms) degrade $\sigma_0$ by 9--12\%, because they correct SST without adjusting SSS, while the proposed CDDPM improves it by 8\% (the best MAE) and its extremes by 22\%, thanks to the joint denoising of the three variables, which plays the role of the cross-variable terms missing in these BLUEs. The gains are consistent across years and seasons (Table~\ref{tab:years}, Fig.~\ref{fig:timeseries}): SST improves by 27\% and 22\%, SSS by 16\% and 15\% and $\sigma_0$ by 8\% in both years; the SST error of the CDDPM follows that of MEDREA24 except in early summer 2019, and CDDPM+TN is the closest to L4 for SLA in every week. With 95\% bootstrap intervals of about $\pm$4\% for SST and SSS, the SST, SSS and $\sigma_0$ gains over NEMO, the SSS gain over DiffDA and the SLA gain of CDDPM+TN are significant.

The ensemble of the proposed CDDPM carries information beyond its mean: the SST CRPS is 23\% lower than the MAE of the mean (0.319 vs 0.414\,$^\circ$C) and the SSS CRPS 21\% lower (0.139 vs 0.175). The spread of the members is smaller than the error of the mean, with SSR of 0.50 (SST), 0.26 (SLA) and 0.41 (SSS) and min--max coverage of 68\%, 54\% and 51\%. The ensemble is therefore under-dispersive, particularly for SLA, whose spread underestimates the error by a factor of about four: its low CRPS reflects mainly the accuracy of the members, and the spread should be regarded as a lower bound of the uncertainty rather than as a calibrated estimate. DiffDA, started from pure noise, has a larger spread for SLA and SSS (SSR 0.47 and 0.70) and a smaller one for SST (0.24), presumably because the dense observations re-imposed at every step make the members collapse. 

 In the CDDPM, all members start from the same pointwise estimate $\tilde{\mathbf{x}}$, so they sample the uncertainty of the learned correction but not that of background and observations; perturbing $\mathbf{s}$ and $\mathbf{o}$ with their error statistics, as in the stochastic ensemble Kalman filter, could improve the calibration of the spread without changing the network, a direction that we leave to future work (Section~\ref{sec:discussion}).

\begin{table}

\centering
\caption{Errors over the two test years. Best value of each column in bold.}
\label{tab:main}
\small
\resizebox{\linewidth}{!}{%
\begin{tabular}{lcccccccccccc}
\toprule
 & \multicolumn{4}{c}{SST vs L4 [$^\circ$C]} & \multicolumn{2}{c}{SLA vs L4 [cm]} & \multicolumn{3}{c}{SSS vs MEDREA24 [psu]} & \multicolumn{3}{c}{$\sigma_0$ vs MEDREA24 [kg\,m$^{-3}$]} \\
\cmidrule(lr){2-5}\cmidrule(lr){6-7}\cmidrule(lr){8-10}\cmidrule(lr){11-13}
Method & MAE\dn & CRPS\dn & unobs.\dn & extr.\dn & MAE\dn & CRPS\dn & MAE\dn & CRPS\dn & extr.\dn & MAE\dn & CRPS\dn & extr.\dn \\
\midrule
NEMO & 0.552 & 0.552 & 0.675 & 0.479 & 5.05 & 5.05 & 0.207 & 0.207 & 0.105 & 0.178 & 0.178 & 0.152 \\
MEDREA24 & 0.416 & 0.416 & 0.497 & 0.362 & 4.47 & 4.47 & -- & -- & -- & -- & -- & -- \\
Direct insertion & 0.405 & 0.405 & 0.675 & 0.361 & 5.05 & 5.05 & 0.207 & 0.207 & 0.105 & 0.194 & 0.194 & 0.160 \\
OI & 0.385 & 0.385 & 0.543 & 0.355 & 5.19 & 5.19 & 0.207 & 0.207 & 0.105 & 0.199 & 0.199 & 0.164 \\
UNet-BC & 0.495 & 0.495 & 0.599 & 0.451 & 4.65 & 4.65 & 0.211 & 0.211 & 0.290 & 0.183 & 0.183 & 0.222 \\
DiffDA & \best{0.356} & 0.337 & \best{0.440} & \best{0.340} & 4.86 & 3.90 & 0.206 & 0.148 & 0.258 & 0.170 & \best{0.126} & 0.195 \\
\midrule
CDDPM (proposed) & 0.414 & \best{0.319} & 0.514 & 0.376 & 4.94 & 4.28 & \best{0.175} & \best{0.139} & \best{0.062} & \best{0.165} & 0.128 & \best{0.119} \\
CDDPM+TN (post-processing) & 0.431 & 0.338 & 0.511 & 0.436 & \best{3.30} & \best{2.95} & \best{0.175} & \best{0.139} & \best{0.062} & 0.177 & 0.139 & 0.129 \\
\bottomrule
\end{tabular}}
\end{table}

\begin{table}

\centering
\caption{MAE reduction with respect to NEMO (\%) in each test year. Best value of each column in bold.}
\label{tab:years}
\small
\begin{tabular}{lcccccccc}
\toprule
 & \multicolumn{2}{c}{SST\up} & \multicolumn{2}{c}{SLA\up} & \multicolumn{2}{c}{SSS\up} & \multicolumn{2}{c}{$\sigma_0$\up} \\
\cmidrule(lr){2-3}\cmidrule(lr){4-5}\cmidrule(lr){6-7}\cmidrule(lr){8-9}
Method & 2009 & 2019 & 2009 & 2019 & 2009 & 2019 & 2009 & 2019 \\
\midrule
MEDREA24 & 24.6 & 24.6 & 9.9 & 12.8 & -- & -- & -- & -- \\
Direct insertion & 30.5 & 21.9 & 0.1 & 0.0 & 0.0 & 0.0 & $-$8.7 & $-$9.1 \\
OI & 34.8 & 24.7 & $-$5.7 & 0.0 & 0.0 & 0.0 & $-$13.3 & $-$10.1 \\
UNet-BC & 11.8 & 8.2 & 7.9 & 7.8 & $-$2.8 & $-$0.8 & $-$6.7 & 1.1 \\
DiffDA & \best{40.4} & \best{29.4} & 1.3 & 6.2 & $-$0.6 & 1.8 & $-$1.7 & \best{9.6} \\
\midrule
CDDPM (proposed) & 27.0 & 22.2 & 2.4 & 2.2 & \best{15.9} & \best{15.4} & \best{7.8} & 7.5 \\
CDDPM+TN (post-processing) & 27.5 & 14.6 & \best{35.2} & \best{34.3} & \best{15.9} & \best{15.4} & 4.7 & $-$2.3 \\
\bottomrule
\end{tabular}
\end{table}

\subsection{Physical consistency}
\label{subsec:physics}

\begin{figure}
    \centering
    \includegraphics[width=0.9\linewidth]{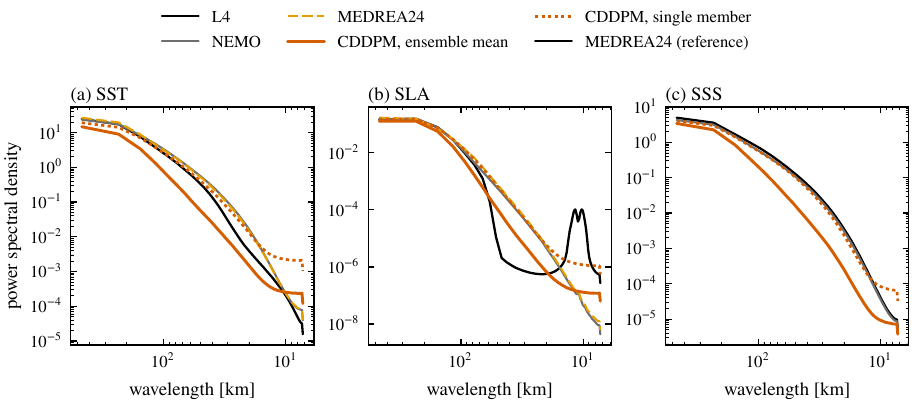}
    \caption{Zonal wavenumber spectra over the two test years.}
    \label{fig:spectra}
\end{figure}

\begin{figure}
    \centering
    \includegraphics[width=0.7\linewidth]{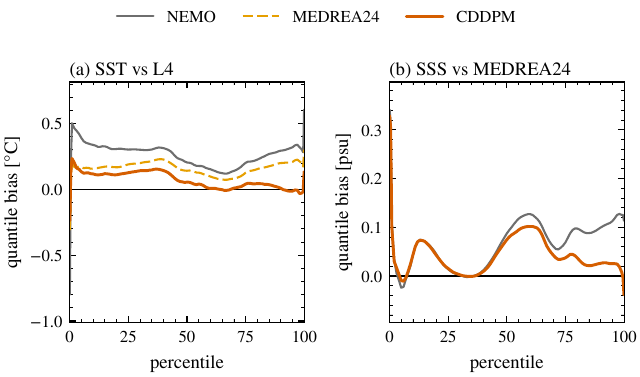}
    \caption{Quantile bias with respect to the reference over the two test years.}
    \label{fig:tails}
\end{figure}

Diffusion outputs are often described as smooth \cite{smooth1,smooth2,smooth3}. Since each member is a possible ocean state, Table~\ref{tab:physics} evaluates single fields. According to these diagnostics, the members of the proposed CDDPM have the small-scale SST variance closest to L4 (PSD ratio 1.71, against 2.00--2.30), gradients as sharp as OI and MEDREA24, the vorticity variability of L4 (ratio 1.01), a kinetic energy close to NEMO, and the variability and upper tail of salinity of the reanalysis; their SST front detection equals NEMO (F1 0.39), below DiffDA (0.51). The spectra (Fig.~\ref{fig:spectra}) show that the members follow NEMO and MEDREA24 down to about 20\,km, with a flat tail of residual noise at the shortest scales, while the ensemble mean loses variance below 100\,km (21\% of the small-scale SST variance of L4): the members should be used when more realistic fields are needed, the mean when the minimum error is sought. The L4 SLA spectrum drops below 100\,km, as the product maps along-track data. The quantile bias, i.e.\ the difference between the quantiles of the field and of the reference (Fig.~\ref{fig:tails}), shows that the proposed CDDPM reduces the warm bias of NEMO at all SST percentiles, below MEDREA24 (bias of the daily 99th percentile 0.10 vs 0.49 and 0.30\,$^\circ$C), and the bias of the high-salinity tail by about two thirds.

Table~\ref{tab:tn} quantifies the trade-off of the TN. Since the TN is trained to reproduce L4, its gain against L4 is expected by construction: it improves the match with L4 (SLA MAE $-33\%$ and CRPS $-31\%$) by moving the fields towards the statistics of this smooth product, but at the cost of the physical consistency of the fields: for the SLA members it halves the small-scale variance (1.47 to 0.78, i.e.\ below that of L4, which itself lacks the scales below about 100\,km, Fig.~\ref{fig:spectra}), and reduces the front F1 (0.33 to 0.17) and the kinetic energy ratio (1.17 to 0.69); it degrades SST (MAE $+4\%$, and in 2019 the reduction with respect to NEMO drops from 22\% to 15\%), introduces a cold tail bias and reduces the $\sigma_0$ gain from 8\% to 1\%, since it corrects SST without adjusting SSS. The TN therefore trades physical and cross-variable consistency for agreement with a gridded product: it is useful for L4-like SLA maps but not for SST or when dynamically consistent fields are required; as a post-processing, both fields can be provided, and we regard the output of the proposed CDDPM as the main analysis.

\begin{table}
\centering
\caption{Physical diagnostics of single fields (one member for the ensemble methods) over the two test years. Target value in parentheses; best value in bold.}
\label{tab:physics}
\small
\resizebox{\linewidth}{!}{%
\begin{tabular}{lcccccc}
\toprule
 & \multicolumn{2}{c}{SST vs L4} & \multicolumn{2}{c}{SLA vs L4} & \multicolumn{2}{c}{SSS vs MEDREA24} \\
\cmidrule(lr){2-3}\cmidrule(lr){4-5}\cmidrule(lr){6-7}
Method & PSD$_{<50}$ (1) & $|\nabla|$ ratio (1) & KE ratio (1) & $\zeta$ std ratio (1) & std ratio (1) & p99 [psu] (0) \\
\midrule
NEMO & 2.30 & 1.19 & \best{1.12} & 0.95 & 1.03 & 0.09 \\
MEDREA24 & 2.12 & 1.16 & 1.29 & 1.05 & -- & -- \\
OI & 2.00 & 1.12 & 1.48 & 1.12 & 1.03 & 0.09 \\
DiffDA & 2.18 & \best{1.08} & 1.38 & 1.19 & 0.95 & $-$0.19 \\
\midrule
CDDPM (proposed) & \best{1.71} & 1.12 & 1.17 & \best{1.01} & \best{1.00} & \best{0.00} \\
\bottomrule
\end{tabular}}
\end{table}

\begin{table}
\centering
\caption{Trade-off of the tail network over the two test years: accuracy against L4 (SLA, SST) and MEDREA24 ($\sigma_0$), and physical diagnostics of the SLA members against L4. Target value in parentheses; better value in bold.}
\label{tab:tn}
\small
\resizebox{\linewidth}{!}{%
\begin{tabular}{lccccccc}
\toprule
 & \multicolumn{2}{c}{SLA [cm]} & SST [$^\circ$C] & $\sigma_0$ [kg\,m$^{-3}$] & \multicolumn{3}{c}{SLA members} \\
\cmidrule(lr){2-3}\cmidrule(lr){4-4}\cmidrule(lr){5-5}\cmidrule(lr){6-8}
Method & MAE\dn & CRPS\dn & MAE\dn & MAE\dn & PSD$_{<50}$ (1) & front F1 (1) & KE ratio (1) \\
\midrule
CDDPM (proposed) & 4.94 & 4.28 & \best{0.414} & \best{0.165} & 1.47 & \best{0.33} & \best{1.17} \\
CDDPM+TN (post-processing) & \best{3.30} & \best{2.95} & 0.431 & 0.177 & \best{0.78} & 0.17 & 0.69 \\
\bottomrule
\end{tabular}}
\end{table}

\subsection{Ablation study}
\label{subsec:ablation}

Table~\ref{tab:ablation} removes one component at a time, with retrained variants following the same protocol. Without simulation conditioning the SSS error grows by 17\% and that of salinity extremes by 59\%, and zeroing it at inference triples the SST error, while the slightly better SST shows that dense observations alone constrain SST. Latent injection gives the SST gain over simulation-only generation (12\%). Land masking improves SSS by 10\% and salinity extremes by 28\%, presumably because noise generated over land contaminates the coastal points, where river plumes produce the strongest anomalies. Without diffusion ($\bar t=0$) the SSS error increases by 19\% and the SST and SSS CRPS by 26\% and 50\%: the reverse process transfers information to unobserved variables and regions and generates the ensemble; a single denoising step recovers the deterministic but not the probabilistic skill (SSS CRPS $+11\%$). The TN reduces the SLA error by 33\% at a 4\% cost on SST  and at the cost of physical consistency (Table~\ref{tab:tn}). Reducing the model to 1.1 M parameters leaves SST unchanged but increases the SSS error by 10\% and that of salinity extremes by 30\%, i.e.\ the capacity is spent on the unobserved part of the problem. The architectural components matter mostly for salinity: cross-attention and the linear schedule (instead of the cosine one, \cite{nichol2021improved}) improve SSS by 5--6\% and its extremes by 21--23\%, and the date embedding by 3\%.

\begin{table}
\centering
\caption{Ablation study: change of the error (\%, positive = worse, changes of at least 10\% in bold) with respect to the reference, whose absolute values are given in the last rows.}
\label{tab:ablation}
\small
\resizebox{\linewidth}{!}{%
\begin{tabular}{llccccccc}
\toprule
 & & \multicolumn{2}{c}{SST} & SLA & \multicolumn{2}{c}{SSS} & $\sigma_0$ & SSS \\
\cmidrule(lr){3-4}\cmidrule(lr){6-7}
Component & Variant & MAE & CRPS & MAE & MAE & CRPS & MAE & extr. \\
\midrule
\multicolumn{9}{l}{Components (relative to CDDPM)} \\
Simulation conditioning & trained without simulation & $-$8 & +2 & +2 & \best{+17} & \best{+36} & \best{+17} & \best{+59} \\
 & simulation zeroed at inference & \best{+192} & \best{+231} & $-$7 & \best{+31} & \best{+35} & \best{+127} & \best{+253} \\
Latent observation injection & none (noised simulation only) & \best{+12} & \best{+14} & +0 & +0 & +1 & $-$3 & +0 \\
Land masking & noise and loss also on land & $-$4 & $-$5 & +1 & \best{+10} & \best{+12} & +8 & \best{+28} \\
Diffusion sampling & none ($\bar t=0$) & $-$2 & \best{+26} & +3 & \best{+19} & \best{+50} & \best{+22} & \best{+68} \\
 & single denoising step & $-$1 & +7 & $-$0 & +2 & \best{+11} & +1 & +1 \\
Tail network & added (CDDPM+TN) & +4 & +5 & \best{$-$33} & +0 & +0 & +7 & $-$0 \\
\midrule
\multicolumn{9}{l}{Size and architecture} \\
Model size & 1.1 M instead of 4.2 M (CDDPM-XS) & $-$4 & $-$0 & +1 & \best{+10} & \best{+18} & +9 & \best{+30} \\
Cross-attention & convolutional fusion only & $-$4 & $-$1 & +1 & +5 & \best{+10} & +5 & \best{+21} \\
Date embedding & removed & $-$3 & $-$4 & +1 & +3 & +4 & +3 & +8 \\
Noise schedule & cosine instead of linear & $-$3 & +0 & +1 & +6 & \best{+12} & +5 & \best{+23} \\
\midrule
\multicolumn{2}{l}{reference CDDPM (absolute values)} & 0.415 & 0.320 & 4.93 & 0.175 & 0.139 & 0.164 & 0.062 \\
\multicolumn{2}{l}{reference CDDPM-XS (absolute values)} & 0.399 & 0.319 & 5.00 & 0.193 & 0.164 & 0.180 & 0.081 \\
\bottomrule
\end{tabular}}
\end{table}

\subsection{Sensitivity, model size and cost}
\label{subsec:sensitivity}
Table~\ref{tab:tstart} reports, for each injection step, the lowest MAE over the weights $\lambda_c$ on the selection grid of Section~\ref{subsec:selection}, i.e.\ every 7 days with 3 members, so that its values differ slightly from those of Table~\ref{tab:main}. From $\bar t=50$ to 400 the SST error increases by 11--14\% and the SSS error decreases by 12--13\% in both years, together with the SLA error (about 2\%): densely observed variables prefer a small $\bar t$, which preserves the injected information, and unobserved ones a longer generative correction. Beyond $\bar t=400$ all errors grow again, so that $\bar t=400$ is the best compromise among the three variables. The selected $\bar t=400$ is the same in both years, and so are the weights ($\lambda_\mathrm{SST}=1$, $\lambda_\mathrm{SLA}=0.4$--$0.8$); at $\bar t=400$ the SLA error varies by less than 1\% over the whole range of $\lambda_\mathrm{SLA}$, and the SST error by 7--15\% from $\lambda_\mathrm{SST}=1$ to 0. Since $\lambda_c$ is selected empirically, this is only an indirect measure of the sensitivity to the observation noise, and, together with the unobserved points and the year without SLA observations, it gives only a partial view of the sensitivity to observation density; systematic experiments with thinned or perturbed observations are left to future work (Section~\ref{sec:discussion}).

Table~\ref{tab:cost} compares the size and cost of three versions of the network: the compact CDDPM-XS, the proposed CDDPM and the larger CDDPM-L. Training and the timings of the networks use one NVIDIA RTX 4090 GPU (24\,GB), with 10 members for the ensemble methods. The time of one reverse step is measured for each network; the time per analysed day is measured for the CDDPM and, for the other two networks, which were timed at different injection steps, estimated as 400 times the time per step. Larger networks bring limited benefits at a much higher cost. From 1.1 M to 4.2 M parameters the time per step doubles and the gain is confined to salinity (SSS MAE $-9\%$, SST CRPS unchanged). From 4.2 M to 30.2 M parameters the scores are practically unchanged (SST CRPS 0.319\,$^\circ$C, SSS MAE $-0.6\%$), while the training time grows by 2.6 times, the time per step by 6.4 times and the memory by 2 times. The CDDPM is trained in 19\,h and assimilates one day in 66\,s, 2.5 times less than DiffDA (164\,s), which runs all $T$ reverse steps with the same network, and the TN adds only 0.1\,s. The deterministic methods are much faster, since they require a single evaluation instead of an iterative sampling: direct insertion and OI, on CPU, and UNet-BC take 0.003--0.02\,s per day, but they provide no ensemble and, as shown in Section~\ref{subsec:da}, correct neither the unobserved salinity nor the surface density. Training and inference of the CDDPM are therefore affordable on a single workstation GPU. For reference, OceanVar takes about 4 minutes per day on 36 CPU cores, an indicative figure for a different, three-dimensional problem.
\begin{table}
\centering
\caption{Sensitivity to the injection step: best MAE over $\lambda_c$ (SLA in cm). Best value of each column in bold.}
\label{tab:tstart}
\small
\begin{tabular}{lcccccc}
\toprule
 & \multicolumn{2}{c}{SST [$^\circ$C]\dn} & \multicolumn{2}{c}{SLA [cm]\dn} & \multicolumn{2}{c}{SSS [psu]\dn} \\
\cmidrule(lr){2-3}\cmidrule(lr){4-5}\cmidrule(lr){6-7}
$\bar t$ & 2009 & 2019 & 2009 & 2019 & 2009 & 2019 \\
\midrule
50 & \best{0.395} & \best{0.359} & 5.08 & 5.06 & 0.190 & 0.219 \\
100 & 0.401 & 0.366 & 5.07 & 5.05 & 0.187 & 0.216 \\
150 & 0.408 & 0.373 & 5.07 & 5.04 & 0.184 & 0.212 \\
200 & 0.417 & 0.379 & 5.06 & 5.03 & 0.181 & 0.209 \\
300 & 0.436 & 0.390 & 5.03 & 5.01 & 0.174 & 0.200 \\
400 (selected) & 0.452 & 0.399 & \best{5.00} & \best{4.98} & \best{0.167} & \best{0.190} \\
500 & 0.462 & 0.410 & 5.01 & 5.02 & 0.169 & 0.191 \\
\bottomrule
\end{tabular}
\end{table}

\begin{table}
\centering
\caption{Model size and computational cost (10 members).}
\label{tab:cost}
\small
\begin{tabular}{lccccccc}
\toprule
 & Parameters & Training & Reverse & Day at & GPU memory & SST CRPS & SSS MAE \\
Model & [M] & [h] & step [s] & $\bar t=400$ [s] & [GB] & [$^\circ$C] & [psu] \\
\midrule
CDDPM-XS & 1.1 & 12.2 & 0.082 & $\approx$33 & 4.9 & 0.318 & 0.193 \\
CDDPM (proposed) & 4.2 & 18.7 & 0.163 & 66.2 & 8.5 & 0.319 & 0.175 \\
CDDPM-L & 30.2 & 48.3 & 1.041 & $\approx$416 & 17.0 & 0.319 & 0.174 \\
\bottomrule
\end{tabular}
\end{table}
%======================================================================
\section{Discussion and conclusions}
\label{sec:discussion}
We presented a CDDPM that is trained once on simulation--reanalysis pairs and, at inference time, either bias-corrects the simulation or assimilates satellite observations through a single latent injection, which we showed to be the forward-noised version of a pointwise best linear unbiased estimate, which the reverse diffusion can be interpreted to extend through learned spatial and cross-variable error correlations that a BLUE, such as OI, has to prescribe. Without observations, it reduces the SST and SSS errors of the free model in both test years and over most of the basin. With observations, it reduces the SST error by 25\% with the lowest SST CRPS among the compared methods, and gives the lowest salinity and surface-density errors without salinity observations, at about one minute per day on one GPU; with the tail network, a post-processing towards L4, the SLA error against L4 decreases by 34--35\%, below that of the operational reanalysis, but at the cost of physical consistency, so that the tail network is a post-processing for L4-like SLA maps rather than part of the assimilation. Compared with DiffDA-type re-injection, the proposed latent injection is 2.5 times cheaper and better for SST CRPS, salinity and surface density, while DiffDA is more accurate for deterministic SST, so the two strategies are complementary. The selected $\bar t$ and $\lambda$ are stable across years, and $\lambda_c$ can in principle be set from the expected error ratio of Eq.~\eqref{eq:lambda}, although here it is selected empirically. Each configuration was trained once, owing to the computational cost: the consistency of the gains in the two test years, the equal SST CRPS of two independently trained networks of different size (Table~\ref{tab:cost}) and ablation effects larger than the bootstrap intervals indicate that the conclusions do not depend on a single run, although the variability across training runs remains to be quantified. Similarly, the sensitivity to observation density and noise was assessed only indirectly, through the unobserved points, the year without SLA observations and the sensitivity to $\lambda_c$, and the ensemble spread is not calibrated. Future work will extend the evaluation to other basins, observing configurations, including thinned and perturbed observations, and multiple training runs, calibrate the ensembles by perturbing background and observations, explore adaptive choices of $\bar t$ and $\lambda$, and extend the approach to three-dimensional states.

\section*{Code and data availability}
The code, configuration files and the scripts that produce all tables and figures are available at \url{https://github.com/CMCC-Foundation/CDDPM_for_DA}. The datasets are distributed by the Copernicus Marine Service and the CMCC Foundation.

\printcredits

\bibliographystyle{cas-model2-names}

\bibliography{reference}

@inproceedings{ddpm,
 author = {Ho, Jonathan and Jain, Ajay and Abbeel, Pieter},
 booktitle = {Advances in Neural Information Processing Systems},
 editor = {H. Larochelle and M. Ranzato and R. Hadsell and M.F. Balcan and H. Lin},
 pages = {6840--6851},
 publisher = {Curran Associates, Inc.},
 title = {Denoising Diffusion Probabilistic Models},
 url = {https://proceedings.neurips.cc/paper_files/paper/2020/file/4c5bcfec8584af0d967f1ab10179ca4b-Paper.pdf},
 volume = {33},
 year = {2020}
}

@ARTICLE{cddpm1,
  author={Saharia, Chitwan and Ho, Jonathan and Chan, William and Salimans, Tim and Fleet, David J. and Norouzi, Mohammad},
  journal={IEEE Transactions on Pattern Analysis and Machine Intelligence}, 
  title={Image Super-Resolution via Iterative Refinement}, 
  year={2023},
  volume={45},
  number={4},
  pages={4713-4726},
  doi={10.1109/TPAMI.2022.3204461}}

@inproceedings{cddpm2,
  author    = {Mou, Chong and Wang, Xintao and Xie, Liangbin and Wu, Yanze and Zhang, Jian and Qi, Zhongang and Shan, Ying},
  title     = {{T2I-Adapter}: Learning Adapters to Dig Out More Controllable Ability for Text-to-Image Diffusion Models},
  booktitle = {Proceedings of the AAAI Conference on Artificial Intelligence},
  volume    = {38},
  number    = {5},
  pages     = {4296--4304},
  year      = {2024},
  doi       = {10.1609/aaai.v38i5.28226}
}

@InProceedings{interp,
    author    = {Zhang, Zhixing and Han, Ligong and Ghosh, Arnab and Metaxas, Dimitris N. and Ren, Jian},
    title     = {SINE: SINgle Image Editing With Text-to-Image Diffusion Models},
    booktitle = {Proceedings of the IEEE/CVF Conference on Computer Vision and Pattern Recognition (CVPR)},
    month     = {June},
    year      = {2023},
    pages     = {6027-6037}
}

@ARTICLE{tn1,
  author={Zhang, Kun and Geng, Xupu and Yan, Xiao-Hai},
  journal={IEEE Geoscience and Remote Sensing Letters}, 
  title={Prediction of 3-D Ocean Temperature by Multilayer Convolutional LSTM}, 
  year={2020},
  volume={17},
  number={8},
  pages={1303-1307},
  doi={10.1109/LGRS.2019.2947170}}

@ARTICLE{tn2,
  author={Zuo, Xinyi and Zhou, Xiaofeng and Guo, Daquan and Li, Shuai and Liu, Shurui and Xu, Chunhui},
  journal={IEEE Geoscience and Remote Sensing Letters}, 
  title={Ocean Temperature Prediction Based on Stereo Spatial and Temporal 4-D Convolution Model}, 
  year={2022},
  volume={19},
  number={},
  pages={1-5},
  doi={10.1109/LGRS.2021.3100915}}

@article{bias_corr,
title = {Bias correction techniques for uncertainty reduction of long-term metocean data for ocean renewable energy systems},
journal = {Renewable Energy},
volume = {219},
pages = {119404},
year = {2023},
issn = {0960-1481},
doi = {https://doi.org/10.1016/j.renene.2023.119404},
url = {https://www.sciencedirect.com/science/article/pii/S0960148123013198},
author = {Markel Penalba and Chao Guo and Ander Zarketa-Astigarraga and Giulia Cervelli and Giuseppe Giorgi and Bryson Robertson}
}

@book{Kalnay_2002,
  author    = {Kalnay, Eugenia},
  title     = {Atmospheric Modeling, Data Assimilation and Predictability},
  publisher = {Cambridge University Press},
  address   = {Cambridge},
  year      = {2002},
  doi       = {10.1017/CBO9780511802270}
}

@inproceedings{diffDA,
  author    = {Huang, Langwen and Gianinazzi, Lukas and Yu, Yuejiang and Dueben, Peter D. and Hoefler, Torsten},
  title     = {{DiffDA}: a Diffusion Model for Weather-scale Data Assimilation},
  booktitle = {Proceedings of the 41st International Conference on Machine Learning},
  series    = {Proceedings of Machine Learning Research},
  volume    = {235},
  pages     = {19798--19815},
  publisher = {PMLR},
  year      = {2024}
}

@article{unifiednotation,
  title={Unified Notation for Data Assimilation : Operational, Sequential and Variational},
  author={Kayo Ide and Philippe Courtier and Michael Ghil and Andrew C. Lorenc},
  journal={Journal of the Meteorological Society of Japan. Ser. II},
  volume={75},
  number={1B},
  pages={181-189},
  year={1997},
  doi={10.2151/jmsj1965.75.1B_181}
}

@article{varMethodReview,
author = {Bannister, R. N.},
title = {A review of operational methods of variational and ensemble-variational data assimilation},
journal = {Quarterly Journal of the Royal Meteorological Society},
volume = {143},
number = {703},
pages = {607-633},
doi = {https://doi.org/10.1002/qj.2982},
url = {https://rmets.onlinelibrary.wiley.com/doi/abs/10.1002/qj.2982},
eprint = {https://rmets.onlinelibrary.wiley.com/doi/pdf/10.1002/qj.2982},
year = {2017}
}

@book{dafundaments,
  author    = {Evensen, Geir and Vossepoel, Femke C. and {van Leeuwen}, Peter Jan},
  title     = {Data Assimilation Fundamentals: A Unified Formulation of the State and Parameter Estimation Problem},
  series    = {Springer Textbooks in Earth Sciences, Geography and Environment},
  publisher = {Springer},
  address   = {Cham},
  year      = {2022},
  doi       = {10.1007/978-3-030-96709-3}
}

@misc{pathak2022,
      title={FourCastNet: A Global Data-driven High-resolution Weather Model using Adaptive Fourier Neural Operators}, 
      author={Jaideep Pathak and Shashank Subramanian and Peter Harrington and Sanjeev Raja and Ashesh Chattopadhyay and Morteza Mardani and Thorsten Kurth and David Hall and Zongyi Li and Kamyar Azizzadenesheli and Pedram Hassanzadeh and Karthik Kashinath and Animashree Anandkumar},
      year={2022},
      eprint={2202.11214},
      archivePrefix={arXiv},
      primaryClass={physics.ao-ph},
      url={https://arxiv.org/abs/2202.11214}, 
}

@article{gencast,
  author  = {Price, Ilan and Sanchez-Gonzalez, Alvaro and Alet, Ferran and Andersson, Tom R. and El-Kadi, Andrew and Masters, Dominic and Ewalds, Timo and Stott, Jacklynn and Mohamed, Shakir and Battaglia, Peter and Lam, Remi and Willson, Matthew},
  title   = {Probabilistic weather forecasting with machine learning},
  journal = {Nature},
  volume  = {637},
  number  = {8044},
  pages   = {84--90},
  year    = {2025},
  doi     = {10.1038/s41586-024-08252-9}
}

@article{yan2023bias,
  author  = {Yan, Changxiang and Zhu, Jiang},
  title   = {A Simple Bias Correction Scheme in Ocean Data Assimilation},
  journal = {Journal of Marine Science and Engineering},
  volume  = {11},
  number  = {1},
  pages   = {205},
  year    = {2023},
  doi     = {10.3390/jmse11010205}
}

@article{bocquet2021collapse,
  author  = {Morzfeld, Matthias and Hodyss, Daniel and Snyder, Chris},
  title   = {What the collapse of the ensemble {Kalman} filter tells us about particle filters},
  journal = {Tellus A: Dynamic Meteorology and Oceanography},
  volume  = {69},
  number  = {1},
  pages   = {1283809},
  year    = {2017},
  doi     = {10.1080/16000870.2017.1283809}
}

@article{grudzien2021penkf,
  author  = {Hou, Elizabeth and Lawrence, Earl and Hero, Alfred O.},
  title   = {Penalized ensemble {Kalman} filters for high dimensional non-linear systems},
  journal = {PLOS ONE},
  volume  = {16},
  number  = {3},
  pages   = {e0248046},
  year    = {2021},
  doi     = {10.1371/journal.pone.0248046}
}

@article{grudzien2022nonlinear,
  author  = {Grooms, Ian},
  title   = {A comparison of nonlinear extensions to the ensemble {Kalman} filter: {Gaussian} anamorphosis and two-step ensemble filters},
  journal = {Computational Geosciences},
  volume  = {26},
  number  = {3},
  pages   = {633--650},
  year    = {2022},
  doi     = {10.1007/s10596-022-10141-x}
}

@article{he2024icebcnet,
title = {A deep learning-based bias correction model for Arctic sea ice concentration towards MITgcm},
journal = {Ocean Modelling},
volume = {188},
pages = {102326},
year = {2024},
issn = {1463-5003},
doi = {https://doi.org/10.1016/j.ocemod.2024.102326},
url = {https://www.sciencedirect.com/science/article/pii/S1463500324000131},
author = {Shijin Yuan and Shichen Zhu and Xiaodan Luo and Bin Mu}
}

@article{fang2022dlEnkf,
title = {Deep learning-enhanced ensemble-based data assimilation for high-dimensional nonlinear dynamical systems},
journal = {Journal of Computational Physics},
volume = {477},
pages = {111918},
year = {2023},
issn = {0021-9991},
doi = {https://doi.org/10.1016/j.jcp.2023.111918},
url = {https://www.sciencedirect.com/science/article/pii/S002199912300013X},
author = {Ashesh Chattopadhyay and Ebrahim Nabizadeh and Eviatar Bach and Pedram Hassanzadeh}
}

@Article{os-5-495-2009,
AUTHOR = {Simon, E. and Bertino, L.},
TITLE = {Application of the Gaussian anamorphosis to assimilation in a 3-D coupled physical-ecosystem  model of the North Atlantic with the EnKF: a twin experiment},
JOURNAL = {Ocean Science},
VOLUME = {5},
YEAR = {2009},
NUMBER = {4},
PAGES = {495--510},
URL = {https://os.copernicus.org/articles/5/495/2009/},
DOI = {10.5194/os-5-495-2009}
}

@article{ReaHR,
  author  = {Escudier, Romain and Clementi, Emanuela and Cipollone, Andrea and Pistoia, Jenny and Drudi, Massimiliano and Grandi, Alessandro and Lyubartsev, Vladislav and Lecci, Rita and Aydogdu, Ali and Delrosso, Damiano and Omar, Mohamed and Masina, Simona and Coppini, Giovanni and Pinardi, Nadia},
  title   = {A High Resolution Reanalysis for the {Mediterranean} Sea},
  journal = {Frontiers in Earth Science},
  volume  = {9},
  pages   = {702285},
  year    = {2021},
  doi     = {10.3389/feart.2021.702285}
}

@book{prince,
  author = {Prince, Simon J.D.},
  description = {udlbook},
  publisher = {MIT Press},
  title = {Understanding Deep Learning},
  url = {http://udlbook.com},
  year = 2023
}

@article{ThemeBsl2012,
author = {Ahmed, Kazi and Wang, Guiling and Silander, John and Wilson, Adam and Allen, Jenica and Horton, Radley},
year = {2013},
month = {01},
pages = {320–332},
title = {Statistical downscaling and bias correction of climate model outputs for climate change impact assessment in the U.S. northeast},
volume = {100},
journal = {Global and Planetary Change},
doi = {10.1016/j.gloplacha.2012.11.003}
}

@Article{coppini2023,
AUTHOR = {Coppini, G. and Clementi, E. and Cossarini, G. and Salon, S. and Korres, G. and Ravdas, M. and Lecci, R. and Pistoia, J. and Goglio, A. C. and Drudi, M. and Grandi, A. and Aydogdu, A. and Escudier, R. and Cipollone, A. and Lyubartsev, V. and Mariani, A. and Cret\`{\i}, S. and Palermo, F. and Scuro, M. and Masina, S. and Pinardi, N. and Navarra, A. and Delrosso, D. and Teruzzi, A. and Di Biagio, V. and Bolzon, G. and Feudale, L. and Coidessa, G. and Amadio, C. and Brosich, A. and Mir\'o, A. and Alvarez, E. and Lazzari, P. and Solidoro, C. and Oikonomou, C. and Zacharioudaki, A.},
TITLE = {The Mediterranean Forecasting System -- Part 1: Evolution and performance},
JOURNAL = {Ocean Science},
VOLUME = {19},
YEAR = {2023},
NUMBER = {5},
PAGES = {1483--1516},
URL = {https://os.copernicus.org/articles/19/1483/2023/},
DOI = {10.5194/os-19-1483-2023}
}

@article{smooth1,
  author  = {Hirabayashi, Yuta and Matsuoka, Daisuke},
  title   = {Data-Driven Mesoscale Weather Forecasting Combining {Swin-Unet} and Diffusion Models},
  journal = {SOLA},
  volume  = {21},
  pages   = {516--524},
  year    = {2025},
  doi     = {10.2151/sola.2025-062}
}

@misc{smooth2,
  author        = {Saccardi, Carlo and Pierzyna, Maximilian and {S{\'a}ez de Oc{\'a}riz Borde}, Haitz and Monaco, Simone and Meo, Cristian and Li{\`o}, Pietro and Saathof, Rudolf and Joseph, Geethu and Dauwels, Justin},
  title         = {Assessing the Geographic Generalization and Physical Consistency of Generative Models for Climate Downscaling},
  year          = {2025},
  eprint        = {2510.13722},
  archivePrefix = {arXiv},
  primaryClass  = {cs.LG},
  url           = {https://arxiv.org/abs/2510.13722}
}

@ARTICLE{smooth3,
author={He, Chunming and Shen, Yuqi and Fang, Chengyu and Xiao, Fengyang and Tang, Longxiang and Zhang, Yulun and Zuo, Wangmeng and Guo, Zhenhua and Li, Xiu},
journal={ IEEE Transactions on Pattern Analysis \& Machine Intelligence },
title={{ Diffusion Models in Low-Level Vision: A Survey }},
year={2025},
volume={47},
number={06},
ISSN={1939-3539},
pages={4630-4651},
doi={10.1109/TPAMI.2025.3545047},
url = {https://doi.ieeecomputersociety.org/10.1109/TPAMI.2025.3545047},
publisher={IEEE Computer Society},
address={Los Alamitos, CA, USA},
month=jun}

@inproceedings{meng2022sdedit,
  title={SDEdit: Guided Image Synthesis and Editing with Stochastic Differential Equations},
  author={Chenlin Meng and Yutong He and Yang Song and Jiaming Song and Jiajun Wu and Jun-Yan Zhu and Stefano Ermon},
  booktitle={International Conference on Learning Representations},
  year={2021},
  url={https://api.semanticscholar.org/CorpusID:245704504}
}

@article{lugmayr2022repaint,
  title={RePaint: Inpainting using Denoising Diffusion Probabilistic Models},
  author={Andreas Lugmayr and Martin Danelljan and Andr{\'e}s Romero and Fisher Yu and Radu Timofte and Luc van Gool},
  journal={2022 IEEE/CVF Conference on Computer Vision and Pattern Recognition (CVPR)},
  year={2022},
  pages={11451-11461},
  url={https://api.semanticscholar.org/CorpusID:246240274}
}

@article{chung2023dps,
  title={Diffusion Posterior Sampling for General Noisy Inverse Problems},
  author={Hyungjin Chung and Jeongsol Kim and Michael T. McCann and Marc Louis Klasky and J. C. Ye},
  journal={ArXiv},
  year={2022},
  volume={abs/2209.14687},
  url={https://api.semanticscholar.org/CorpusID:252596252}
}

@article{rozet2023sda,
  title={Score-based Data Assimilation},
  author={François Rozet and Gilles Louppe},
  journal={ArXiv},
  year={2023},
  volume={abs/2306.10574},
  url={https://api.semanticscholar.org/CorpusID:259202755}
}

@article{nichol2021improved,
  title={Improved Denoising Diffusion Probabilistic Models},
  author={Alex Nichol and Prafulla Dhariwal},
  journal={ArXiv},
  year={2021},
  volume={abs/2102.09672},
  url={https://api.semanticscholar.org/CorpusID:231979499}
}

@inproceedings{ronneberger2015unet,
  title={U-Net: Convolutional Networks for Biomedical Image Segmentation},
  author={Olaf Ronneberger and Philipp Fischer and Thomas Brox},
  booktitle={International Conference on Medical Image Computing and Computer-Assisted Intervention},
  year={2015},
  url={https://api.semanticscholar.org/CorpusID:3719281}
}

@article{gneiting2007strictly,
  title={Strictly Proper Scoring Rules, Prediction, and Estimation},
  author={Tilmann Gneiting and Adrian E. Raftery},
  journal={Journal of the American Statistical Association},
  year={2007},
  volume={102},
  pages={359 - 378},
  url={https://api.semanticscholar.org/CorpusID:1878582}
}

@article{ferro2014fair,
  title={Fair scores for ensemble forecasts},
  author={Christopher A. T. Ferro},
  journal={Quarterly Journal of the Royal Meteorological Society},
  year={2014},
  volume={140},
  url={https://api.semanticscholar.org/CorpusID:53420543}
}

@article{fortin2014spread,
  title={Why Should Ensemble Spread Match the RMSE of the Ensemble Mean},
  author={Vincent Fortin and Mabrouk Abaza and François Anctil and Richard Turcotte},
  journal={Journal of Hydrometeorology},
  year={2014},
  volume={15},
  pages={1708-1713},
  url={https://api.semanticscholar.org/CorpusID:129369098}
}

@article{fablet2021learning,
  title={Learning Variational Data Assimilation Models and Solvers},
  author={Ronan Fablet and Bertrand Chapron and Lucas Drumetz and {\'E}tienne M{\'e}min and Olivier Pannekoucke and François Rousseau},
  journal={Journal of Advances in Modeling Earth Systems},
  year={2020},
  volume={13},
  url={https://api.semanticscholar.org/CorpusID:220793854}
}

@article{brajard2020combining,
  title={Combining data assimilation and machine learning to emulate a dynamical model from sparse and noisy observations: a case study with the Lorenz 96 model},
  author={Julien Brajard and Alberto Carrassi and Marc Bocquet and Laurent Bertino},
  journal={ArXiv},
  year={2019},
  volume={abs/2001.01520},
  url={https://api.semanticscholar.org/CorpusID:182218600}
}

@article{cheng2023review,
author = {Cheng, Sibo and Quilodrán-Casas, César and Ouala, Said and Farchi, Alban and Liu, Che and Tandeo, Pierre and Fablet, Ronan and Lucor, Didier and Iooss, Bertrand and Brajard, Julien and Xiao, Dunhui and Janjic, Tijana and Ding, Weiping and Guo, Yike and Carrassi, Alberto and Bocquet, Marc and Arcucci, R.},
year = {2023},
month = {06},
pages = {1361-1387},
title = {Machine Learning With Data Assimilation and Uncertainty Quantification for Dynamical Systems: A Review},
volume = {10},
journal = {IEEE/CAA Journal of Automatica Sinica},
doi = {10.1109/JAS.2023.123537}
}

@article{millero1981international,
title = {International one-atmosphere equation of state of seawater},
journal = {Deep Sea Research Part A. Oceanographic Research Papers},
volume = {28},
number = {6},
pages = {625-629},
year = {1981},
issn = {0198-0149},
doi = {https://doi.org/10.1016/0198-0149(81)90122-9},
url = {https://www.sciencedirect.com/science/article/pii/0198014981901229},
author = {Frank J. Millero and Alain Poisson},
}

@article{hamill2001interpretation,
author = {Hamill, Thomas},
year = {2000},
month = {09},
pages = {},
title = {Interpretation Of Rank Histograms For Verifying Ensemble Forecasts},
volume = {129},
journal = {Monthly Weather Review},
doi = {10.1175/1520-0493(2001)129<0550:IORHFV>2.0.CO;2}
}

@article{ballarotta2019resolutions,
author = {Ballarotta, Maxime and Ubelmann, Clément and Pujol, Isabelle and Taburet, Guillaume and Fournier, Florent and Legeais, Jean-François and Yannice, Faugere and Delepoulle, Antoine and Chelton, Dudley and Gerald, Dibarboure and Picot, Nicolas},
year = {2019},
month = {08},
pages = {1091-1109},
title = {On the resolutions of ocean altimetry maps},
volume = {15},
journal = {Ocean Science},
doi = {10.5194/os-15-1091-2019}
}

@article{belkin2009algorithm,
title = {An algorithm for oceanic front detection in chlorophyll and SST satellite imagery},
journal = {Journal of Marine Systems},
volume = {78},
number = {3},
pages = {319-326},
year = {2009},
note = {Special Issue on Observational Studies of Oceanic Fronts},
issn = {0924-7963},
doi = {https://doi.org/10.1016/j.jmarsys.2008.11.018},
url = {https://www.sciencedirect.com/science/article/pii/S0924796309000682},
author = {Igor M. Belkin and John E. O'Reilly},
}

@article{pujol2016duacs,
author = {Pujol, Isabelle and Yannice, Faugere and Taburet, Guillaume and Dupuy, S. and Pelloquin, Camille and Michaël, Ablain and Picot, N.},
year = {2016},
month = {01},
pages = {1-48},
title = {DUACS DT2014 : the new multi-mission altimeter dataset reprocessed over 20 years},
journal = {Ocean Science Discussions},
doi = {10.5194/os-2015-110}
}

@article{kunsch1989jackknife,
author = {Künsch, Hans},
year = {1989},
month = {09},
pages = {},
title = {The Jackknife and the Bootstrap for General Stationary Observations},
volume = {17},
journal = {The Annals of Statistics},
doi = {10.1214/aos/1176347265}
}

\end{document}